\documentclass[12pt]{article}
\usepackage{amsmath}
\usepackage{amssymb}
\usepackage{amsthm}
\usepackage{booktabs}
\usepackage{array}
\usepackage[titletoc,title]{appendix}
\usepackage{graphicx}
\usepackage{float}
\usepackage{wrapfig}
\numberwithin{equation}{section}
\usepackage[left=0.88in,right=0.88in,top=0.86in,bottom=0.92in]{geometry}
\usepackage{setspace}
\PassOptionsToPackage{hyphens}{url}
\usepackage[linktocpage]{hyperref}

\newtheorem{theorem}{Theorem}
\newtheorem{lemma}{Lemma}
\newtheorem{proposition}{Proposition}
\newtheorem{corollary}{Corollary}
\theoremstyle{remark}
\newtheorem{remark}{Remark}
\newtheorem{status}{Status note}

\newcommand{\AdS}{\mathrm{AdS}}
\newcommand{\dd}{\,\mathrm{d}}
\newcommand{\T}{\mathcal{T}}
\newcommand{\Ren}{\mathcal{R}}
\newcommand{\Mp}{M_{\mathrm{P}}}
\newcommand{\phf}{\phi_f}
\newcommand{\pht}{\phi_t}
\newcommand{\phtop}{\phi_{\mathrm{top}}}
\newcommand{\phstar}{\phi_*}
\newcommand{\sigcrit}{\sigma_{\mathrm{crit}}}
\newcommand{\sigdeg}{\sigma_{\mathrm{deg}}}

\DeclareMathOperator{\sech}{sech}

\begin{document}

\title{\bf Exact Tension Bounds and the Non-Existence of Regular Coleman--de Luccia Bounces \\ in a Quartic AdS$_4$ Scalar Model \ \ \\ \ }

\author{{\bf M. Naghdi \footnote{E-Mail: m.naghdi@ilam.ac.ir} } \\
\textit{Department of Physics, Faculty of Basic Sciences}, \\
\textit{University of Ilam, Ilam, West of Iran.}}

\date{\today}
\maketitle
\enlargethispage{0.1cm}
\thispagestyle{empty}
\vspace{-0.5cm}

\begin{center}
\textbf{Abstract}
\end{center}

We derive an explicit potential-dependent lower bound on the integrated scalar gradient for regular $O(4)$-symmetric Coleman--de Luccia bounces between two four-dimensional anti-de Sitter (AdS$_4$) vacua. Combining this lower bound with the general geometric upper bound on the same quantity yields a two-sided constraint, without invoking the thin-wall approximation, and provides an exclusion criterion computable directly from the scalar potential and the AdS$_4$ scales of the two vacua. Strict monotonicity of the profile is also established; it is needed for the supplementary potential-dependent upper bound, but not for the two bounds underlying the non-existence criterion. Within the thin-wall junction description, the wall-tension condition is both necessary and sufficient for a finite-radius stationary junction solution, with bubble radius and Euclidean action diverging as the inverse square root of the distance to the critical tension. \\
For an explicit quartic potential, the lower bound exceeds the geometric ceiling by a factor of $11.6$, and a complementary energy-dissipation bound, certified by outward-rounded interval arithmetic, is violated as well. No regular nontrivial bounce with the standard false-vacuum boundary condition therefore exists; two families of neighbouring potentials ($225$ models) show that this is not a fine-tuned feature. As a consistency check, genuine bounces constructed where the obstruction is absent satisfy all bounds and exact identities and reproduce thin-wall predictions to sub-percent accuracy, while quantifying the slack of the potential-only criterion. \\
The barrier top is Breitenlohner--Freedman stable at the scalar level, and the Hawking--Moss configuration is inadmissible at fixed conformal-boundary data. The result excludes one specified semiclassical saddle; it does not establish absolute stability of the false vacuum or determine the total decay rate.

\vspace{0.3cm}
%\noindent\textbf{Keywords:} false-vacuum decay; Coleman--de Luccia instanton; anti-de Sitter space; AdS$_4$; Hawking--Moss configuration; domain-wall tension; non-existence theorem; energy-dissipation argument; interval arithmetic.

\newpage
\setlength{\topmargin}{-0.7in}
\pagenumbering{arabic}
\setcounter{page}{2}
%\tableofcontents

%=====================================================================
\section{Introduction} \label{sec:intro}

The decay of a metastable vacuum through bubble nucleation is governed in the semiclassical approximation by Euclidean bounces \cite{Coleman1977,CallanColeman1977}. With gravity, the bounce is the $O(4)$-symmetric Coleman--de Luccia (CdL) solution \cite{CDL1980}; in de Sitter (dS) space the Hawking--Moss (HM) configuration \cite{HawkingMoss1982} and the Parke interpolation formula \cite{Parke1983} provide complementary descriptions. When the false vacuum is AdS, a new feature appears: the Euclidean friction $3\rho'/\rho$ in the scalar equation -- where $\rho(\xi)$ is the areal radius of the $O(4)$ geometry, defined in Section~\ref{sec:setup} -- does not vanish at large radius but saturates at $3/L_f$, with $L_f$ the AdS radius of the false vacuum. The undershoot--overshoot argument of flat space does not guarantee a bounce.  Within the thin-wall (TW) junction description, a finite-radius solution exists only when the wall tension is below the critical value $\sigcrit=2(H_t-H_f)$, where $H=1/L$ is the inverse AdS radius of the corresponding vacuum and subscripts $t,f$ denote the true and false vacua, in units $8\pi G=1$. This threshold is the TW gravitational bound for an AdS-to-AdS transition; it should not be interpreted, by itself, as a sufficient condition for the existence of a solution of the full thick-wall field equations. Whether the TW critical-tension condition admits an exact, potential-dependent generalisation for thick walls, and whether such a criterion can establish the non-existence of regular bounces for concrete AdS potentials, are the central questions addressed in this paper. 

Existence criteria for gravitational bounce solutions have been studied from several complementary perspectives. For dS false vacua, a sufficient condition involving the curvature of the potential at the barrier top, together with a corresponding necessary condition requiring the same curvature inequality to hold somewhere within the barrier, is derived in \cite{BalekDemetrian2004}. More general studies have examined restrictions on the barrier curvature and the range of parameters supporting bounce solutions in gravity-coupled scalar theories \cite{WongEtAl2018}. In particular, the latter work also discusses solutions connecting two AdS vacua with a scale factor that diverges asymptotically, under a boundary-value problem distinct from the compact dS case. These results provide important context for the present problem, but they do not replace the potential-dependent global bounds derived below for the prescribed asymptotically AdS boundary condition. For a comprehensive review of the semiclassical formalism of false-vacuum decay, including its gravitational extensions, see \cite{Devoto2022}.

For asymptotically AdS false vacua, three logically distinct questions must be separated: whether a regular nonhomogeneous solution exists; whether it is a saddle with the fluctuation structure appropriate to tunnelling; and whether its renormalised action difference defines a decay exponent in a specified ensemble \cite{GH1977}, \cite{Skenderis2002}. A non-existence theorem addresses the first question without, by itself, settling the fluctuation structure or the interpretation of the renormalised action as a decay exponent. The distinction between standard fast-falloff and more general designer-gravity boundary conditions also matters: positive-energy conclusions depend on the boundary condition and on which global branch of an auxiliary superpotential exists \cite{HertogHorowitz2005}, \cite{Amsel2007}.

The specific potential studied in this work is motivated by the broader context of Kaluza--Klein reductions of eleven-dimensional (11D) supergravity (SUGRA) on $\AdS_4\times S^7/\mathbb{Z}_k$ and their 3D holographic duals \cite{Naghdi2024, Naghdi2026}. Even if these reductions do not yield the precise coefficients used here, the potential remains an admissible phenomenological single-scalar model.
More broadly, vacuum decay in AdS has been studied from gravitational and holographic perspectives. These include the holographic interpretation of AdS vacuum bubbles and CdL transitions \cite{Maldacena2010}, \cite{Barbon2010}, \cite{GhoshEtAl2021}, \cite{Oshita2024}, as well as searches for such configurations in AdS compactifications \cite{DibitettoPetri2023}. The theoretical background includes positive-energy theorems and their superpotential formulations \cite{Witten1981}, \cite{Boucher1984}, \cite{Townsend1984}, \cite{GHW1983}, \cite{CveticSoleng1997}, as well as the Breitenlohner--Freedman (BF) stability bound \cite{BF1982} and the spectral properties of the Laplacian on hyperbolic space \cite{McKean1970}. Other possible decay mechanisms, such as vacuum decay seeded by pre-existing black holes \cite{GMMM2018}, are distinct from the regular $O(4)$-symmetric configurations considered here. Accordingly, the absence of the CdL saddle established in this paper excludes one specific semiclassical decay channel; it does not, by itself, establish an instability of the underlying supergravity theory or of any putative dual conformal field theory.

%For a general review of false-vacuum decay and its semiclassical gravitational extensions, see \cite{Devoto2022}. 

\paragraph{Contributions:}
\begin{enumerate}
\item[(i)] An exact, approximation-free necessary condition for the existence of a regular $O(4)$ bounce between two AdS vacua, reducible to a criterion depending on the potential only (Theorem~\ref{thm:twosided} and Corollary~\ref{cor:criterion}). It rests on three structural lemmas proved here: energy and expansion-rate bounds, the location of the starting point and \emph{strict monotonicity} of the profile (Section~\ref{sec:lemmas}).

\item[(ii)] A closed-form TW solution with a sharp threshold: the wall tension $\sigma$ must satisfy $\sigma<\sigcrit$, and both the bubble radius and the Euclidean action diverge as $(1-\sigma/\sigma_{\rm crit})^{-1/2}$ when this bound is saturated (Section~\ref{sec:thinwall}).

\item[(iii)] A non-existence theorem for an explicit quartic AdS potential (Theorem~\ref{thm:nonexist}), with two quantitatively different contradictions, one certified by interval arithmetic.

\item[(iv)] Complementary diagnostics: shooting, constraint monitoring, global identities, a turning-point audit, collocation, superpotential continuation, two neighbouring-potential audits ($45$ and $180$ models), the HM/renormalised-action discussion and two off-shell trial profiles.

\item[(v)] A non-vacuous test of the machinery: genuine CdL bounces constructed for the rescaled family $V(\phi/c)$ in the regime where the TW condition is satisfied, on which the lemmas, the identities, the two-sided bound and the TW formulas are checked (Section~\ref{sec:bounces}). This also quantifies the slack in the potential-only criterion.
\end{enumerate}

\paragraph{What is and is not claimed:}
Theorems~\ref{thm:twosided}, \ref{thm:nonexist} and \ref{thm:thinwall} are mathematical statements, proved below. Numerical diagnostics are consistent with, but are not the basis of, the non-existence result. The theorem excludes a single semiclassical saddle (regular $O(4)$, single field, false-vacuum boundary condition). It does not exclude non-$O(4)$ or multi-field channels, singular configurations, other boundary ensembles or seeded decay, and it does not imply that the total decay rate vanishes. Absence of this saddle should not be rephrased as $B=\infty$ for the Euclidean bounce action $B$. We make no claim of priority for the broad phenomenon of AdS non-existence.

The paper is organised as follows: Section~\ref{sec:setup} fixes conventions and derives the equations and exact identities. Section~\ref{sec:model} specifies the model; Section~\ref{sec:lemmas} proves the structural lemmas; Section~\ref{sec:general} derives the general bound; Section~\ref{sec:proof} proves non-existence for the reference potential. Section~\ref{sec:thinwall} solves the TW problem. Section~\ref{sec:identities} records two global necessary conditions. Section~\ref{sec:numerics} reports the numerical diagnostics and the two neighbouring-potential audits. Section~\ref{sec:bounces} constructs genuine bounces in the rescaled family. Sections~\ref{sec:HM} to \ref{sec:trial} treat constant-field configurations, the superpotential and off-shell profiles. Section~\ref{sec:scope} summarises scope and outlook. Appendices contain technical derivations, numerical settings and the verification summary.

%=====================================================================
\section{Setup, boundary conditions and exact identities} \label{sec:setup}

\subsection{Conventions}

We work in Euclidean signature $(+,+,+,+)$ and set $\kappa\equiv8\pi G=1$\footnote{Remark~\ref{rem:kappa} restores $\kappa$.}.
The cosmological constant is contained in $V$, so a constant field at an extremum gives AdS with $L^2=-3/V$ and $H\equiv1/L=\sqrt{-V/3}$. The Riemann tensor is normalised so that spheres have $R>0$ and AdS has $R<0$. The Euclidean action, obtained from the Lorentzian one by the Wick rotation
$t=-i\tau$, is
\begin{equation}
S_E=\int\dd^4x\sqrt{g}\Big[-\tfrac12R+\tfrac12(\nabla\phi)^2+V(\phi)\Big]
-\oint\dd^3x\sqrt{h}\,K+S_{\rm ct},
\label{eq:action}
\end{equation}
where the overall factor of $i$ relating $S_E$ to the Lorentzian action, together with $\sqrt{-g}\to-i\sqrt{g_E}$,  produces the
$-\tfrac12R$ term and gives the kinetic and potential contributions a $+$ sign; here $(\nabla\phi)^2=g^{\mu\nu}\partial_\mu\phi\,\partial_\nu\phi\ge0$ with respect to the Euclidean metric and $V$ may be negative (as in the AdS vacua below). $h_{ab}$ is the induced metric on the boundary, $K=h^{ab}K_{ab}$ is the trace of the extrinsic curvature with the outward-pointing normal and $S_{\rm ct}$ collects the boundary counterterms required for an asymptotically
AdS comparison; the Gibbons--Hawking (GH) term is as usual \cite{GH1977}, \cite{Skenderis2002} (Section~\ref{sec:HM}, Appendix~\ref{Appendix.C}).

\subsection{The \texorpdfstring{$O(4)$}{O(4)} system}

With
\begin{equation}
\dd s^2=\dd\xi^2+\rho(\xi)^2\dd\Omega_3^2,\qquad\int\dd\Omega_3=2\pi^2,
\label{eq:metric}
\end{equation}
where $\xi$ is the radial coordinate, $\rho(\xi)$ is the areal radius of the three-sphere orbits and $2\pi^2$ is the volume of the unit round $S^3$, one finds
\begin{equation}
R=-6\Big[\frac{\rho''}{\rho}+\frac{\rho'^2-1}{\rho^2}\Big].
\label{eq:ricci}
\end{equation}
As a check, \eqref{eq:ricci} gives $R=0$ for $\rho=\xi$ (flat space), $R=+12/L^2$ for $\rho=L\sin(\xi/L)$ (the round $S^4$ of radius $L$), and $R=-12/L^2$ for $\rho=L\sinh(\xi/L)$ (AdS), all verified symbolically. Varying \eqref{eq:action} with respect to $\phi$ and the metric, and specializing to the $O(4)$-symmetric ansatz \eqref{eq:metric}, gives the scalar equation, the Einstein constraint and the second-order Einstein equation:
\begin{align}
\phi''+3\frac{\rho'}{\rho}\phi'&=V'(\phi),\label{eq:scalar}\\
\rho'^2&=1+\frac{\rho^2}{3}\Big(\tfrac12\phi'^2-V(\phi)\Big),
\label{eq:constraint}\\
\rho''&=-\frac{\rho}{3}\big(\phi'^2+V(\phi)\big).\label{eq:rho}
\end{align}
Only two of these are independent: solving \eqref{eq:scalar} and \eqref{eq:rho} together with the regular-centre conditions ensures that \eqref{eq:constraint} holds for all $\xi$. This follows from diffeomorphism invariance and is verified explicitly in Appendix~\ref{Appendix.A}.

\subsection{Boundary conditions and hypotheses}

A \emph{regular bounce} is a solution on $[0,\infty)$ satisfying the following two conditions:
\begin{enumerate}
\item[\textbf{(H1)}] \emph{Regular centre}: $\rho(0)=0, \rho'(0)=1, \phi(0)=\phi_0, \phi'(0)=0$, with $\rho(\xi)>0$ for $\xi>0$, and the local expansions
\begin{equation}
\phi=\phi_0+\frac{V'(\phi_0)}{8}\xi^2+O(\xi^4),
\qquad
\rho=\xi-\frac{V(\phi_0)}{18}\xi^3+O(\xi^5).
\label{eq:expansion}
\end{equation}
Geometrically, $\rho(0)=0$ with $\rho'(0)=1$ means that the Euclidean section has a regular pole, analogous to the north pole of a sphere; the higher coefficients follow from substituting into \eqref{eq:scalar} and \eqref{eq:rho} order by order (Appendix~\ref{Appendix.A}). The value $\phi_0$ is the single free parameter (the ``central value'') that labels
a candidate bounce; the scans of Section~\ref{sec:numerics} vary $\phi_0$ to test whether any choice satisfies (H2).

\item[\textbf{(H2)}] \emph{False-vacuum scalar boundary condition}: $\phi\longrightarrow\phi_f, \phi'\longrightarrow0, (\xi\to\infty)$. \\
Physically, (H1) describes the centre of a nucleated bubble and (H2) the undisturbed false vacuum far from it.
\end{enumerate}

A solution is \emph{nontrivial} if $\phi\not\equiv\phi_f$. Condition (H2) requires only that $\phi$ \emph{approaches} $\phf$; it does not specify the rate. Together with the field equations it implies $\rho\to\infty$ and $\rho'/\rho\to H_f$, so the metric approaches the pure AdS$_4$ form $\rho_f(\xi)=H_f^{-1}\sinh(H_f\xi)$; this is proven in Lemma~\ref{lem:energy} and does not have to be assumed separately. (H2) is the weakest boundary condition used in the theorems below; the fast-falloff refinement is needed only for the global identities of Section~\ref{sec:identities}.

To state this refinement, write $\phi=\phf+\delta\phi$ and linearise the scalar equation near the asymptotic boundary. With
$\rho'/\rho\to H_f$, the linearised equation is $\delta\phi''+3H_f\delta\phi'-m_f^2\delta\phi=0$, whose two independent solutions behave as
\begin{equation}
\delta\phi\sim
A_+\,e^{-\Delta_+\xi/L_f}
+A_-\,e^{-\Delta_-\xi/L_f},
\label{eq:twomodes}
\end{equation}
where
\begin{equation}
\Delta_\pm=\frac32\pm
\sqrt{\frac94+m_f^2L_f^2}, \qquad m_f^2=V''(\phf), \qquad \Delta(\Delta-3)=m_f^2L_f^2.
\label{eq:deltas}
\end{equation}
The quantities $\Delta_\pm$ are the dimensionless AdS$_4$/CFT$_3$ scaling dimensions, and the corresponding radial decay rates are
$\lambda_\pm=\Delta_\pm/L_f$, with $\lambda_+>0$ giving decay and $\lambda_-<0$ giving growth toward the boundary.\footnote{For the reference model $m_f^2\simeq3.602>0$, so $\Delta_-\simeq-0.895<0$ and the $\Delta_-$ branch \emph{grows}; more generally $\Delta_-<0$ precisely when $m_f^2>0$, since $L_f^2>0$.} The standard source-free (fast-falloff) condition therefore sets $A_-=0$ and retains only the fast mode:
\begin{equation}
\phi-\phf\sim A_+\,e^{-\Delta_+\xi/L_f}.
\label{eq:fastfalloff}
\end{equation}
Every solution satisfying \eqref{eq:fastfalloff} also satisfies (H2), but not conversely.

At a finite numerical cutoff $X$, this condition is implemented through the Robin boundary condition
\begin{equation}
\phi'(X)+\frac{\Delta_+}{L_f}
\big[\phi(X)-\phf\big]=0,
\label{eq:robin}
\end{equation}
whose residual on the fast-falloff solution is $O(e^{-2\Delta_+X/L_f})$. Imposing only $\phi(X)=\phf$ can instead generate an artificial boundary layer and is not equivalent to \eqref{eq:fastfalloff}. Finally, perturbative stability of the false vacuum against small scalar fluctuations requires the BF bound $m^2L^2\ge-9/4$ \cite{BF1982}; below this bound the fluctuation has no normalisable mode and the vacuum is tachyonically unstable. \footnote{ For the reference model $m_f^2L_f^2\simeq3.485$, well above the bound. The barrier top has $m_{\rm top}^2L_{\rm top}^2\simeq-1.992$, which also satisfies the BF bound and is therefore stable at the scalar level; the corresponding spectral statement and its boundary-condition caveat are given in Section~\ref{sec:HM}.} 

\subsection{Why AdS differs from flat space}

Equation \eqref{eq:scalar} describes motion in the inverted potential $-V$, subject to a friction term $3\rho'/\rho$. In flat space, $\rho=\xi$, so the friction $3/\xi$ vanishes as $\xi\to\infty$, which underlies Coleman's undershoot/overshoot argument. By contrast, in pure AdS,
\begin{equation}
3\frac{\rho'}{\rho}
=\frac{3}{L}\coth\!\Big(\frac{\xi}{L}\Big)
\longrightarrow\frac{3}{L}
\qquad(\xi\gg L);
\label{eq:friction}
\end{equation}
so the friction is bounded below by $3/L$ at large $\xi$, and the vanishing-friction mechanism of the flat-space argument is unavailable; existence of a bounce is therefore not automatic.

\subsection{Two exact identities and the on-shell action}

Define
\begin{equation}
E\equiv\tfrac12\phi'^2-V(\phi),
\qquad
f\equiv\frac{\rho'}{\rho}.
\label{eq:Ef}
\end{equation}
The field equations \eqref{eq:scalar}--\eqref{eq:rho} imply the following exact identities:
\begin{align}
E'&=-3f\,\phi'^2,
\label{eq:Eprime}\\
f'&=-\frac{1}{\rho^2}-\frac12\phi'^2,
\label{eq:fprime}
\end{align}
while the Einstein constraint takes the form
\begin{equation}
f^2=\frac{1}{\rho^2}+\frac{E}{3}.
\label{eq:constraint-f}
\end{equation}
These identities follow directly from the field equations, without any approximation. Their numerical implementation is independently checked to a relative accuracy of $10^{-13}$ on the test trajectories (Section~\ref{sec:identities-test}) and on genuine bounces (Section~\ref{sec:bounces}).

We next give the corresponding on-shell Euclidean action. Using \eqref{eq:ricci}, integrating by parts, and including the
GH boundary contribution, the boundary total derivative cancels. The remaining bulk expression can then be simplified using the Einstein constraint, yielding
\begin{equation}
S_E\big|_{\rm on-shell}
=4\pi^2\int\dd\xi\big[\rho^3V(\phi)-3\rho\big].
\label{eq:onshell}
\end{equation}
Two independent limits confirm the normalisation of \eqref{eq:onshell}. For dS space, $\rho=H^{-1}\sin(H\xi)$ on $[0,\pi/H]$ gives
$S_E=-8\pi^2/H^2=-A_{\rm hor}/4G$, with $A_{\rm hor}$ the horizon area; and for pure AdS, with cutoff $x_c=\xi_{\rm cut}/L$, the unrenormalised action is
\begin{equation}
S_E=4\pi^2L^2(1-\cosh^3x_c),
\label{eq:AdScutoff}
\end{equation}
which diverges as the cutoff is taken to infinity, with the cutoff dependence matching the counterterm structure of Appendix~\ref{Appendix.C}. The $-3\rho$ term in \eqref{eq:onshell} is essential: any expression retaining only the kinetic and potential
contributions, such as $\rho^3[\tfrac12\phi'^2+V-V_f]$, is incomplete once gravity is dynamical.

\begin{remark}[Restoring $\kappa$]\label{rem:kappa}
With general $\kappa$, the same equations hold with $\rho''=-(\kappa\rho/3)(\phi'^2+V)$, $\rho'^2=1+(\kappa\rho^2/3)(\tfrac12\phi'^2-V)$, $H^2=-\kappa V/3$ and $\sigcrit=2(H_t-H_f)/\kappa$; the bound \eqref{eq:twosided} becomes $\kappa\int\phi'^2\dd\xi\le2(H_t-H_f)$.
\end{remark}

%=====================================================================
\section{The reference model} \label{sec:model}

We consider a single scalar field in Euclidean AdS$_4$ with a quartic potential of the general form
\begin{equation}
V(\phi)=\Lambda+\frac12 m^2\phi^2-\frac{\delta}{3}\phi^3
+\frac{\lambda}{4}\phi^4-F\phi,
\label{eq:potential-general}
\end{equation}
where the parameters are fixed to
\begin{equation}
\Lambda=-3,\qquad
m^2=-\frac54,\qquad
\delta=\frac{9}{\sqrt6},\qquad
\lambda=6,\qquad
F=\frac{1}{\sqrt{24}}
\left(-2+\frac{3}{\sqrt{24}}\right).
\label{eq:model-parameters}
\end{equation}
Quartic potentials of this type arise in Kaluza--Klein reductions of 11D SUGRA on $\AdS_4\times S^7/\mathbb{Z}_k$
\cite{Naghdi2024,Naghdi2026}, with the parameters subject
to the specific relations imposed by the reduction.
%\footnote{Alternatively, we may regard \eqref{eq:potential-general} as defining a phenomenological single-scalar model.}

Since $V'$ is a cubic and $V\to+\infty$ as $|\phi|\to\infty$, the potential has exactly three stationary points. We denote them $\phf<\phtop<\pht$ (local minimum, local maximum and global minimum, respectively) and note that $V_t<V_f<V_{\rm top}<0$. All full-precision numerical values of the stationary points, their energies, curvatures and the AdS scales are collected in Appendix~\ref{Appendix.B}; the key quantities used in the proofs are:
\begin{equation}
\begin{aligned}
\phf&\simeq-0.35376, &
\phtop&\simeq 0.16699, &
\pht&\simeq 0.79915,\\
V_f&\simeq-3.10070, &
V_{\rm top}&\simeq-2.97467, &
V_t&\simeq-3.18607,
\end{aligned}
\label{eq:extrema-summary}
\end{equation}
\begin{equation}
\varepsilon\equiv V_f-V_t\simeq0.0853680,\qquad
\Delta V\equiv V_{\rm top}-V_f\simeq0.126039,
\label{eq:eps-summary}
\end{equation}
with $\Delta V>\varepsilon$. The corresponding AdS scales are $H_f\simeq1.01665$, $H_t\simeq1.03055$, $\bar H\equiv\tfrac12(H_f+H_t)\simeq1.02360$ and $\bar L\equiv1/\bar H\simeq0.97695$. The false-vacuum fluctuation satisfies $m_f^2L_f^2\simeq3.485>0$, giving $\Delta_+\simeq3.895$; since $3-\Delta_+<0$, the fast mode makes $\rho^3\phi'$ decay (used in Section~\ref{sec:identities}), and the fluctuation about $\phf$ is dual to an irrelevant operator.

An exact factorisation of the potential relative to the false vacuum is
\begin{equation}
V(\phi)-V_f=\frac32(\phi-\phf)^2(\phi-a)(\phi-b),
\label{eq:factor}
\end{equation}
with $a\equiv\phstar\simeq0.55178$ and $b\simeq0.97224$; the identity $2\phf+a+b=2/\sqrt6$ provides an independent check. Hence $V<V_f$ exactly on $(a,b)$ and $V\ge V_f$ elsewhere, with equality only at $\phf$. This factorisation is the key input for Lemmas~\ref{lem:start} and~\ref{lem:mono}: it shows that any configuration with $E<-V_f$ must start at $\phi_0>a$, and combined with the strict monotonicity of Lemma~\ref{lem:mono}, that the field traverses the interval $(\phf,\phi_0]$ exactly once without returning. The analogous factorisation $V-V_t=\tfrac32(\phi-\pht)^2q_+(\phi)$ with $q_+>0$ everywhere, together with the full-precision roots and the closed-form derivation of
$\sigma_\pm$, is given in Appendix~\ref{Appendix.B}.

%=====================================================================
\section{Structural lemmas} \label{sec:lemmas}
Throughout this section, $V$ is any twice continuously differentiable ($C^2$) potential with the structure of Section~\ref{sec:model}: three stationary points ($\phf$, $\phtop$, $\pht$), $V_t<V_f<0$, $V\to+\infty$ as $|\phi|\to\infty$, and the monotonicity pattern stated there. Let $a<b$ denote the two further roots of $V=V_f$ (other than the double root at $\phf$), so $V<V_f$ exactly on $(a,b)$ and $\phtop<a<\pht<b$. Let $(\phi,\rho)$ be a nontrivial regular bounce (H1)--(H2).

\paragraph{Physical interpretation:} The three lemmas below establish fundamental constraints on any regular bounce. Lemma~\ref{lem:energy} shows that the Euclidean geometry is always expanding ($f>0$) and the field always loses energy to gravitational friction ($E$ strictly decreasing). Lemma~\ref{lem:start} restricts the starting point $\phi_0$ to a narrow interval: it must lie above the barrier-relative threshold $a$ (so the field has enough energy to cross the barrier) but below the true vacuum $\pht$ (otherwise it moves away from the false vacuum). Lemma~\ref{lem:mono} is the strongest constraint: the field must decrease monotonically from $\phi_0$ to $\phf$, never turning back. Together, these lemmas show that a bounce in AdS is like a ball rolling down a one-way slope with strong friction -- it must start from the right height and it can never reverse direction. The proofs below are purely mathematical, but this physical picture guides the intuition.

\begin{lemma}[Energy and expansion rate]\label{lem:energy} 
$f>0$, $E$ is strictly decreasing, and
\begin{equation}
-V(\phi_0)=E(0)>E(\xi)>E(\infty)=-V_f>0,\qquad V(\phi_0)<V_f,
\end{equation}
\begin{equation}
f> H_f,\qquad\rho'>1,\qquad\rho\ge\xi.
\end{equation}
\end{lemma}

\begin{proof}
\emph{Step 1: $f>0$.} By \eqref{eq:fprime}, $f'<0$ on $(0,\infty)$, so $f$ is strictly decreasing. Suppose $f(\xi_1)\le0$ for some $\xi_1>0$; then $f(\xi)<f(\xi_1)\le0$ for all $\xi>\xi_1$, so $\rho'=f\rho<0$ on $(\xi_1,\infty)$ (as $\rho>0$). By (H2), $\phi\to\phf$ and $\phi'\to0$, so $E\to-V_f>0$; hence for sufficiently large $\xi$, the constraint gives $\rho'^2=1+\rho^2E/3>1$, i.e.\ $\rho'<-1$: $\rho$ would vanish at a finite $\xi$, contradicting $\rho>0$. Hence $f>0$.

\emph{Step 2.} $E'=-3f\phi'^2\le0$, and $E$ cannot be constant on any nontrivial interval: otherwise $\phi'\equiv0$ there and uniqueness of the field equations would force the constant solution, contradicting nontriviality. So $E$ is strictly decreasing from $E(0)=-V(\phi_0)$ (by (H1)) to $E(\infty)=-V_f$ (by (H2)), which gives the displayed chain and $V(\phi_0)<V_f$. Since $E(\xi)>-V_f$ for every finite $\xi$, the constraint gives $\rho'^2>1$, hence $\rho'>1$ and $\rho\ge\xi$ (in particular $\rho\to\infty$ and $f\to H_f$). Finally, $f^2=\rho^{-2}+E/3>-V_f/3=H_f^2$, so $f>H_f$.
\end{proof}

%?????\begin{remark}[Physical meaning]
%Lemma~\ref{lem:energy} encodes the fact that AdS geometry always expands ($\rho'>0$) and gravitational friction always drains energy from the field ($E'<0$). This is the key difference from flat space, where friction vanishes at large radius.
%\end{remark}

\begin{lemma}[Location of the starting point]\label{lem:start}
$\phi_0\in(a,\pht)$. In particular $\phi_0>a>0.3$ for the reference model and $V'(\phi_0)<0$.
\end{lemma}

\begin{proof}
By Lemma~\ref{lem:energy}, $V(\phi_0)<V_f$; since $V<V_f$ exactly on $(a,b)$ (Section~\ref{sec:model}), $\phi_0\in(a,b)$. If $\phi_0=\pht$, regularity and uniqueness of the field equations force the constant solution, which is trivial. Suppose $\phi_0\in(\pht,b)$. Then $V'(\phi_0)>0$, so $\phi'>0$ for sufficiently small $\xi>0$ by \eqref{eq:expansion}. Let
$\xi_1=\sup\{\xi:\phi'>0\text{ on }(0,\xi)\}$. On $(0,\xi_1)$, $\phi>\phi_0>\pht$ and hence $V'(\phi)>0$, so $(\rho^3\phi')'=\rho^3V'(\phi)>0$; since $\rho^3\phi'\to0$ as $\xi\to0^+$, we have $\rho^3\phi'(\xi_1)>0$ if $\xi_1<\infty$, contradicting $\phi'(\xi_1)=0$ (as $\rho(\xi_1)>0$). Thus $\xi_1=\infty$, $\phi$ is increasing and $\lim_{\xi\to\infty}\phi(\xi)\ge\phi_0>\phf$, contradicting (H2).
\end{proof}

%?????\begin{remark}[Physical meaning]
%Lemma~\ref{lem:start} shows that the field must start from a ``Goldilocks zone'': high enough to have energy to cross the barrier ($\phi_0>a$), but not so high that it moves away from the false vacuum ($\phi_0<\phi_t$).
%\end{remark}

\begin{lemma}[Strict monotonicity]\label{lem:mono}
$\phi'(\xi)<0$ for all $\xi>0$ and $\phi(\xi)>\phf$ for all $\xi$. Consequently the field covers every value of $(\phf,\phi_0]$ exactly once.
\end{lemma}

\begin{proof}
Since $V'(\phi_0)<0$ (Lemma~\ref{lem:start}), \eqref{eq:expansion} gives $\phi'<0$ for sufficiently small $\xi>0$. Suppose $\phi'$ vanishes, and let $\xi_*>0$ be its first zero; define $\phi_c\equiv\phi(\xi_*)$. Since $\phi'<0$ on $(0,\xi_*)$, we have $\phi_c<\phi_0<\pht$ and $\phi''(\xi_*)\ge0$. At $\xi_*$, since $\phi'(\xi_*)=0$, equation \eqref{eq:scalar} gives $\phi''(\xi_*)=V'(\phi_c)$.

If $V'(\phi_c)=0$, then $\phi'(\xi_*)=\phi''(\xi_*)=0$; since the coefficients of \eqref{eq:scalar} are regular at $\xi_*>0$, uniqueness forces $\phi\equiv\phi_c$, contradicting nontriviality. Hence $V'(\phi_c)>0$.

By Lemma~\ref{lem:energy}, $E(\xi_*)>-V_f$ (strict, since $\xi_*$ is finite). With $\phi'(\xi_*)=0$ this gives $-V(\phi_c)>-V_f$, i.e.\ $V(\phi_c)<V_f$. But the only points $\phi<\pht$ with $V'>0$ lie in $(\phf,\phtop)$, where $V>V_f$: a contradiction. Hence $\phi'<0$ for all $\xi>0$. Together with the boundary condition $\phi\to\phf$, strict decrease implies $\phi(\xi)>\phf$ for every finite $\xi$ and the field covers every value of $(\phf,\phi_0]$ exactly once.
\end{proof}

%????\begin{remark}[Physical meaning]
%Lemma~\ref{lem:mono} is the strongest constraint: the field must roll monotonically from $\phi_0$ to $\phi_f$, like a ball on a one-way slope with strong friction. It can never turn back, oscillate, or stop. This makes the bounce path completely predictable and is essential for the two-sided bound in
%Theorem~\ref{thm:twosided}.
%\end{remark}

\begin{remark}[Role of monotonicity]
Lemma~\ref{lem:mono} is stronger than what the lower bound requires: Step~5 of Theorem~\ref{thm:twosided} uses only a total-variation argument, so that half of the bound survives even if monotonicity were to fail for a wider potential class. Monotonicity is needed only for the potential-dependent upper bound $\sigma_+$. The strict decrease proved here is consistent with the turning-point audit of Section~\ref{sec:turning} and with the genuine bounces of Section~\ref{sec:bounces}.
\end{remark}

%=====================================================================
\section{A general exact bound and a potential-only criterion} \label{sec:general}

\paragraph{Physical setup.}
The key idea is to bound the total ``motion'' of the field, measured by the gradient integral $\int_0^\infty\phi'^2\,\dd\xi$. This quantity represents the total kinetic energy dissipated by the field as it rolls from $\phi_0$ to $\phi_f$. We show that this integral is bounded from below by the minimum energy required to cross the barrier, and from above by the geometric constraints of the AdS geometry.

\paragraph{One-sided tensions.}
Define the one-sided tensions
\begin{equation}
\sigma_-\equiv\int_{\phf}^{\phstar}\!\!\sqrt{2[V(\phi)-V_f]}\,\dd\phi,\qquad
\sigma_+\equiv\int_{\phf}^{\pht}\!\!\sqrt{2[V(\phi)-V_t]}\,\dd\phi,\qquad
\sigcrit\equiv2(H_t-H_f),
\label{eq:sigmas}
\end{equation}
where $\phstar=a$ is the first point to the right of $\phtop$ at which $V(\phi)=V_f$ (Section~\ref{sec:model}). Physically, $\sigma_-$ is the \emph{minimum} gradient integral required to traverse the region $[\phf,a]$ where $V\ge V_f$; $\sigma_+$ is the maximum gradient integral allowed by the energy budget $V(\phi_0)\ge V_t$; and $\sigcrit$ is the geometric ceiling set by the difference in AdS scales. Since $V_t<V_f<0$, we have $H_t>H_f$ and hence $\sigcrit>0$.

\begin{theorem}[Exact two-sided bound]\label{thm:twosided}
Every nontrivial regular bounce between two AdS$_4$ vacua satisfies
\begin{equation}
\sigma_-\;\le\;\int_0^\infty\phi'^2\,\dd\xi
=2\int_0^\infty\Big(\frac{1}{\rho_f^2}-\frac{1}{\rho^2}\Big)\dd\xi
\;\le\;\min\bigl\{\sigcrit,\,\sigma_+\bigr\},
\label{eq:twosided}
\end{equation}
where $\rho_i(\xi)=H_i^{-1}\sinh(H_i\xi)$ (here $i=f$, $\rho_t$ appears in Step 1) is the areal radius of pure AdS with scale $L_i=H_i^{-1}$. The middle equality shows that the gradient integral measures the deviation of the geometry from the false-vacuum AdS background.
\end{theorem}

\begin{remark}[Physical interpretation]\label{rem:interpret}
Theorem~\ref{thm:twosided} states that the total field motion $\int\phi'^2$ is squeezed between a lower bound (set by the potential barrier) and an upper bound (set by the AdS geometry). If the lower bound exceeds the upper bound, no bounce can exist: the field cannot traverse the barrier without violating the geometric constraints. This is the core mechanism behind the non-existence result in Section~\ref{sec:proof}.
\end{remark}

\begin{proof}
\emph{Overview of the two upper bounds.}
The right-hand side of \eqref{eq:twosided} combines two independent ceilings: a \emph{geometric} one, $\sigcrit$, fixed by the AdS scales alone and independent of the detailed shape of the potential; and a \emph{potential-dependent} one, $\sigma_+$, obtained by integrating the available energy budget along the field trajectory. The tighter of the two governs. The proof proceeds in five steps: a geometric comparison (Step 1), the exact gradient identity (Step 2), the geometric upper bound (Step 3),
the potential-dependent upper bound (Step 4) and the potential-dependent lower bound (Step 5).

\emph{Step 1: Geometric comparison.} %???Define $\rho_i(\xi)=H_i^{-1}\sinh(H_i\xi)$ for $i=f,t$.???
We first compare the scale factor $\rho(\xi)$ of the bounce with the scale factors of pure Euclidean AdS associated with the two vacua. By Lemma~\ref{lem:energy}, $-V_f\le E(\xi)\le E(0)=-V(\phi_0)\le -V_t$. Using the Einstein constraint $\rho'^2=1+\rho^2E/3$ and $\rho'>0$, we obtain $\sqrt{1+H_f^2\rho^2}\le\rho'\le\sqrt{1+H_t^2\rho^2}$. Integrating from the regular centre ($\rho(0)=0$) gives
\begin{equation}
\rho_f(\xi)\le\rho(\xi)\le\rho_t(\xi).
\label{eq:rho-comparison}
\end{equation}

\emph{Step 2: Exact geometric--gradient identity.}
Let $f_f\equiv\rho_f'/\rho_f=H_f\coth(H_f\xi)$ be the expansion rate of the false-vacuum AdS background, so $f_f'=-\rho_f^{-2}$. By \eqref{eq:fprime}, $(f-f_f)'=\rho_f^{-2}-\rho^{-2}-\tfrac12\phi'^2$. Near the centre, the regular expansions give $f=1/\xi-V(\phi_0)\xi/9+O(\xi^3)$ and $f_f=1/\xi+H_f^2\xi/3+O(\xi^3)$, so $(f-f_f)(0^+)=0$; at infinity $f\to H_f$, so $(f-f_f)(\infty)=0$. Moreover, the geometric comparison \eqref{eq:rho-comparison} gives $0\le\rho_f^{-2}-\rho^{-2}\le\rho_f^{-2}-\rho_t^{-2}$, which is integrable on $(0,\infty)$. Integrating the equation for $(f-f_f)'$ yields the exact identity
\begin{equation}
\tfrac12\int_0^\infty\phi'^2\,\dd\xi
=\int_0^\infty(\rho_f^{-2}-\rho^{-2})\,\dd\xi.
\label{eq:exact-gradient-identity}
\end{equation}

\emph{Step 3: Geometric upper bound.}
Using $\rho\le\rho_t$ from \eqref{eq:rho-comparison}, we find $\tfrac12\int\phi'^2\le\int_0^\infty(\rho_f^{-2}-\rho_t^{-2})\dd\xi$. Since $\rho_i^{-2}=H_i^2/\sinh^2(H_i\xi)$, the integral evaluates to $\lim_{\delta\to0}[H_f\coth(H_f\delta)-H_t\coth(H_t\delta)+H_t-H_f]=H_t-H_f$, using $\int_\delta^\infty H^2\sinh^{-2}(H\xi)\dd\xi=H(\coth H\delta-1)$. Hence
\begin{equation}
\int_0^\infty\phi'^2\,\dd\xi\le2(H_t-H_f)=\sigcrit.
\label{eq:upper-geometric}
\end{equation}
\footnote{This geometric upper bound is closely related to the general gradient bound derived by Masoumi, Paban and Weinberg for bounce solutions with Minkowski or AdS false vacua \cite{MasoumiPabanWeinberg2018}. In their normalisation, their equation (4.3) gives
\[
\int_0^\infty\phi'^2\,\dd\xi
<
\frac{2}{\sqrt{3\kappa}}
\left(\sqrt{|V_t|}-\sqrt{|V_f|}\right),
\]
which, for $\kappa=1$, is precisely $2(H_t-H_f)$. Thus, the geometric upper bound itself is not claimed as new here. The present analysis complements this result by deriving an explicit potential-dependent lower bound $\sigma_-$ and combining it with the geometric upper bound to obtain a criterion for the non-existence of regular bounces. The additional upper estimate $\sigma_+$ follows from the strict-monotonicity result established in Lemma~\ref{lem:mono}.} This geometric upper bound does not require monotonicity
of the scalar profile.

\emph{Step 4: Potential-dependent upper bound.}
By Lemma~\ref{lem:mono}, the scalar profile is strictly decreasing, so we may use $\phi$ as an integration variable:
$\int\phi'^2\dd\xi=\int_{\phf}^{\phi_0}|\phi'|\,|\dd\phi|$. Since $E$ is decreasing, $E(\xi)\le E(0)=-V(\phi_0)$, and the energy relation gives $|\phi'|^2=2(E+V)\le2[V(\phi)-V(\phi_0)]$. By Lemma~\ref{lem:start}, $\phi_0<\pht$, and since $\pht$ is the global minimum, $V(\phi_0)\ge V_t$. Hence $|\phi'|\le\sqrt{2[V(\phi)-V_t]}$, and integrating with $[\phf,\phi_0]\subset[\phf,\pht]$ gives $\int\phi'^2\le\sigma_+$.

\emph{Step 5: Potential-dependent lower bound.}
From Lemma~\ref{lem:energy}, $E(\xi)>-V_f$ at every finite $\xi>0$, so $\tfrac12\phi'^2=E+V\ge V-V_f$. On $[\phf,a]$, $V(\phi)\ge V_f$, so $|\phi'|\ge\sqrt{2(V-V_f)}$. Since $\phi_0>a$ and $\phi(\xi)\to\phf$, the scalar trajectory must cross $[\phf,a]$ at least once. The total variation gives $\int\phi'^2\dd\xi=\int|\phi'|\,|\dd\phi|\ge\int_{\phf}^{a}\sqrt{2(V-V_f)}\,\dd\phi=\sigma_-$. This lower-bound argument does not require monotonicity: any additional crossing contributes a nonnegative amount.
\end{proof}

\begin{corollary}[Potential-only criterion]\label{cor:criterion}
If $\T_-\equiv\sigma_-/\sigcrit>1$ no nontrivial regular $O(4)$ bounce exists. Equivalently, a bounce requires $\sigma_-\le\sigcrit$; a fortiori $\T_{\rm wall}\equiv\int\phi'^2/\sigcrit\le1$.
\end{corollary}

\begin{corollary}[Dissipation form]\label{cor:diss}
Let $D\equiv E(0)-E(\infty)=V_f-V(\phi_0)=\int_0^\infty3f\phi'^2\dd\xi$ be the total energy dissipated by gravitational friction. Then $0<D\le\varepsilon$ and $D\ge3H_f\int\phi'^2\ge3H_f\sigma_-$. Hence a bounce requires $3H_f\sigma_-\le\varepsilon$.
\end{corollary}

\begin{proof}
$D=V_f-V(\phi_0)\le V_f-V_t=\varepsilon$; $f\ge H_f$ by Lemma~\ref{lem:energy}; then use Theorem~\ref{thm:twosided}.
\end{proof}

\begin{remark}[The criterion is sufficient for exclusion, not sharp]\label{rem:notsharp}
The TW threshold \eqref{eq:threshold} is an exact criterion for the existence of a finite-radius stationary junction solution
within the TW description, whereas Corollary~\ref{cor:criterion} uses the lower bound $\sigma_-$ and is therefore only a \emph{sufficient} condition for exclusion. In the rescaled family of Section~\ref{sec:bounces}, the true wall integral is $\int\phi'^2\simeq\sigdeg c=1.37\,\sigma_-c$ (with $\sigdeg$ defined in Section~\ref{sec:prescriptions}), so the rigorous exclusion starts at $c=1/\T_-=0.0865$ whereas the estimated true threshold is $c\simeq0.0631$. The gap is quantified there on exact solutions.
\end{remark}

\begin{remark}[Relation between the two forms]\label{rem:relation}
$\sigcrit=\varepsilon/(3\bar H)$ exactly, since $\varepsilon=3(H_t^2-H_f^2)=6\bar H(H_t-H_f)$. Thus Corollaries~\ref{cor:criterion}
and \ref{cor:diss} compare the same quantity $\sigma_-$ with $\varepsilon/(3\bar H)$ and $\varepsilon/(3H_f)$ respectively: they are two quantitative readings of the same pair of exact identities \eqref{eq:Eprime}--\eqref{eq:fprime}, not logically independent arguments.
\end{remark}

\begin{remark}[Robustness and dimensional scope]\label{rem:robust}
Theorem~\ref{thm:twosided} and Corollaries~\ref{cor:criterion} and \ref{cor:diss} use no TW approximation and remain valid for thick walls and for $V_{\rm top}>0$. The lower bound and the geometric upper bound $\sigcrit$ need no monotonicity
of $\phi$; only the potential-dependent bound $\sigma_+$ uses Lemma~\ref{lem:mono}. The restriction to $O(4)$ is addressed separately in Section~\ref{sec:super}. The numerical factors in \eqref{eq:twosided} are those of four spacetime dimensions: $3=d-1$ in \eqref{eq:Eprime}, $1/3$ in \eqref{eq:constraint} and $2=d-2$ in \eqref{eq:junction}. We state and prove the result for AdS$_4$ only and do not claim a general-dimension generalisation.
\end{remark}

%=====================================================================
\section{Non-existence for the reference model} \label{sec:proof}

\begin{theorem}[Non-existence]\label{thm:nonexist}
For the reference potential of Section~\ref{sec:model}, there is no nontrivial regular $O(4)$ solution of \eqref{eq:scalar}--\eqref{eq:rho} satisfying (H1)--(H2).
\end{theorem}

We establish this in two complementary ways, each of which suffices on its own. Contradiction I (Section~\ref{sec:proof-diss}) bounds from below the energy that the field must dissipate while crossing a fixed interval of the potential and compares it with the energy actually available; it is elementary and is the form certified by outward-rounded interval arithmetic in Appendix~\ref{Appendix.E}. Contradiction II (Section~\ref{sec:proof-grad}) applies the two-sided gradient bound of Theorem~\ref{thm:twosided} directly and gives a much larger relative violation. Neither argument rests on integrating the bounce equations: all inputs are explicit constants of the potential or quadratures of explicit functions. Throughout this section, numerical values are rounded to five decimals; full-precision values are given in Appendix~\ref{Appendix.B} and all ratios are computed from the unrounded numbers.

\subsection{Contradiction I: energy dissipation}\label{sec:proof-diss}

\begin{proposition}[Lower bound on energy dissipation]\label{prop:diss}
Any nontrivial regular bounce for the reference potential would have to satisfy $D=V_f-V(\phi_0)\le\varepsilon\simeq0.08537$, whereas the field equations and the shape of the potential imply
\begin{equation}
D\ge D_{\min}\equiv3H_f\,p_{\min}(0.3-\phtop)\simeq0.18899,
\label{eq:Dmin}
\end{equation}
\begin{equation}
p_{\min}\equiv\sqrt{2[V(0.3)-V_f]}\simeq0.46586 .
\label{eq:pmin}
\end{equation}
The margin is strictly positive,
\begin{equation}
D_{\min}-\varepsilon\simeq0.10362>0,
\label{eq:Dmargin}
\end{equation}
which is incompatible with the required upper bound.
\end{proposition}

\begin{proof}
\emph{Crossing.} By Lemma~\ref{lem:start}, $\phi_0>a>0.3$ with $a\simeq0.55178$, while (H2) requires $\phi\to\phf<\phtop$. By continuity, the trajectory therefore crosses the interval $[\phtop,0.3]$.

\emph{Choice of segment.} Let $\xi_{\rm top}$ be the first point at which $\phi(\xi_{\rm top})=\phtop$ and let $\xi_{0.3}$ be the last point before $\xi_{\rm top}$ at which $\phi(\xi_{0.3})=0.3$. By construction, $\phtop\le\phi(\xi)\le0.3$ throughout $[\xi_{0.3},\xi_{\rm top}]$, and the total variation of $\phi$ on this segment is at least $0.3-\phtop$. This selection uses continuity only and does not assume the global monotonicity of Lemma~\ref{lem:mono}; when that lemma is invoked, the segment is simply the unique one between the two crossings. The value $0.3$ is a convenient round choice: any $\phi_c\in(\phtop,a)$ with $V''<0$ on $[\phtop,\phi_c]$ would serve, giving a slightly different margin.

\emph{Concavity of the potential on the segment.} On $[\phtop,0.3]$, the second derivative $V''(\phi)=18\phi^2-(18/\sqrt6)\phi-\tfrac54$ is a convex quadratic, so its maximum on the compact interval is attained at an endpoint. Both endpoint values are negative, $V''(\phtop)\simeq-1.97517$ and $V''(0.3)\simeq-1.83454$, hence $V''<0$ throughout. Since $V'(\phtop)=0$, it follows that $V'<0$ on $(\phtop,0.3]$, so $V$ is decreasing there and $V(\phi)\ge V(0.3)\simeq-2.99219$.

\emph{Gradient bound on the segment.} By Lemma~\ref{lem:energy}, $E(\xi)\ge-V_f$, so the energy relation gives $\tfrac12\phi'^2=E+V\ge V(\phi)-V_f\ge V(0.3)-V_f$, i.e.\ $|\phi'|\ge p_{\min}$ along the segment; in particular $\phi'^2\ge p_{\min}|\phi'|$ there.

\emph{Dissipation.} Using $f\ge H_f$ (Lemma~\ref{lem:energy}) and the nonnegativity of the integrand,
\begin{equation}
\begin{aligned}
D=\int_0^\infty3f\phi'^2\,\dd\xi
&\ge 3H_f\,p_{\min}\!\int_{\xi_{0.3}}^{\xi_{\rm top}}|\phi'|\,\dd\xi\\
&\ge 3H_f\,p_{\min}\bigl|\phi(\xi_{\rm top})-\phi(\xi_{0.3})\bigr|
= 3H_f\,p_{\min}(0.3-\phtop),
\end{aligned}
\label{eq:Dchain}
\end{equation}
which is \eqref{eq:Dmin}. On the other hand, Corollary~\ref{cor:diss} requires $D=V_f-V(\phi_0)\le V_f-V_t=\varepsilon$. The two bounds are incompatible. The strict positivity of the margin \eqref{eq:Dmargin} is certified by outward-rounded interval arithmetic in Appendix~\ref{Appendix.E}, where the enclosure is quoted in full.
\end{proof}

\subsection{Contradiction II: gradient bound}\label{sec:proof-grad}

The computed values for the reference potential are
\begin{equation}
\sigma_-\simeq0.32127,\quad
\sigma_+\simeq0.55947,\quad
\sigcrit\simeq0.02780,
\label{eq:reference-gradient-values}
\end{equation}
so that
\begin{equation}
\T_-\equiv\frac{\sigma_-}{\sigcrit}\simeq11.55646>1 .
\label{eq:Tminus-reference}
\end{equation}
Theorem~\ref{thm:twosided} would require every nontrivial regular bounce to obey $\sigma_-\le\int_0^\infty\phi'^2\,\dd\xi\le\sigcrit$, i.e.
\begin{equation}
0.32127\;\le\;\int_0^\infty\phi'^2\,\dd\xi\;\le\;0.02780,
\label{eq:impossible-chain}
\end{equation}
which is impossible. Equivalently, the margin is
\begin{equation}
\sigma_--\sigcrit\simeq0.29347>0 .
\label{eq:gradient-margin}
\end{equation}
In dissipation form, the same obstruction reads $3H_f\sigma_-\simeq0.97985\gg \varepsilon$, a factor $\simeq11.47799$ (Corollary~\ref{cor:diss}). The auxiliary ratio $\T_+=\sigma_+/\sigcrit\simeq20.12472$ is quoted for comparison in Section~\ref{sec:thinwall}. Both tension integrals are evaluated in closed form in Appendix~\ref{Appendix.B}, which also discusses the quadrature accuracy required: $\sigma_-$ has a square-root endpoint singularity, so its digits beyond the ninth are not resolved by composite Simpson and the value must be computed with the singularity removed or by adaptive quadrature.

\begin{proof}[Proof of Theorem~\ref{thm:nonexist}]
Proposition~\ref{prop:diss} exhibits a contradiction between the necessary upper and lower bounds on the total energy dissipation. Independently, the gradient bound of Theorem~\ref{thm:twosided} is violated by \eqref{eq:gradient-margin}, as displayed in \eqref{eq:impossible-chain}. Either contradiction alone excludes a nontrivial regular solution satisfying (H1)--(H2).
\end{proof}

\begin{table}[ht]
\centering
\caption{The two complementary contradictions, each sufficient on its own. Entries are the analytic bounds
evaluated numerically and rounded to five decimals; the margin is the amount by
which the lower bound exceeds the upper bound. Full-precision values and the
interval enclosure are given in Appendices~\ref{Appendix.B}
and~\ref{Appendix.E}.}
\label{tab:contradictions}
\begin{tabular}{lccc}
\toprule
Argument & Lower bound & Upper bound & Margin\\
\midrule
I: energy dissipation & $0.18899$ & $0.08537$ & $0.10362$\\
II: gradient integral & $0.32127$ & $0.02780$ & $0.29347$\\
\bottomrule
\end{tabular}
\end{table}

\begin{remark}[Relative strength of the two contradictions]\label{rem:margins}
The two arguments violate different necessary conditions, with dimensionless ratios $D_{\min}/\varepsilon\simeq2.21383$ and
$\T_-=\sigma_-/\sigcrit\simeq11.55646$. Contradiction II therefore gives by far the larger relative separation: the required gradient integral exceeds the geometric ceiling by more than an order of magnitude, whereas a bounce would need $\T_-\le1$. Contradiction I is weaker because it uses only the part of the path inside $[\phtop,0.3]$; note, however, that even its absolute margin $\simeq0.10362$ exceeds the available budget $\varepsilon\simeq0.08537$ itself. We retain it because it is elementary, because it requires neither the global monotonicity of Lemma~\ref{lem:mono} nor the integrated geometric--gradient identity \eqref{eq:exact-gradient-identity}, and because it is the form certified by interval arithmetic in Appendix~\ref{Appendix.E}. Neither contradiction is an artefact of integrating the bounce equations: all inputs are explicit constants of the potential or quadratures of explicit functions.
\end{remark}

\begin{remark}[Beyond the single model]\label{rem:neighbouring}
Corollary~\ref{cor:criterion} is a statement about the potential, so it applies
to any potential with the structure of Section~\ref{sec:model}, not only to the
reference model. In the two neighbouring-potential audits of
Section~\ref{sec:audit}, every structurally admissible member has $\T_->1$ and
is excluded by the same criterion. This concerns the audited families and does
not imply exclusion for every potential with two AdS minima.
\end{remark}

%=====================================================================
\section{Thin-wall limit, threshold and scaling} \label{sec:thinwall}

The TW analysis serves two purposes: it identifies the critical-tension mechanism in a setting where the junction condition can be solved explicitly, and it provides a controlled family for comparison with the genuine bounces of Section~\ref{sec:bounces}. The non-existence result for the reference model follows from the exact bounds of Section~\ref{sec:general} and does not rely on the TW approximation. Throughout this section, $\sigma$ denotes the wall tension of the TW configuration, $\sigma=\int_{\rm wall}\phi'^2\,\dd\xi\simeq\int\sqrt{2[V-V_f]}\,\dd\phi$ in the near-degenerate limit; it is a free parameter of the closed form, whose value depends on the prescription adopted for the wall profile (Section~\ref{sec:prescriptions}). Numerical values are rounded to five decimals (five significant figures for small quantities), with full-precision values in Appendix~\ref{Appendix.B}; all ratios are computed from the unrounded numbers.

\subsection{Junction condition}

The TW regime requires the wall thickness to be small compared with both the bubble radius and the curvature scale, $\delta_w\ll\rho_w$ and $\delta_w\ll L$, with $\delta_w$ the wall thickness \eqref{eq:wall-thickness}. Integrating the exact identity \eqref{eq:fprime} across the wall, the $\rho^{-2}$ term contributes $O(\delta_w/\rho_w^2)$ and drops out at leading order, while $\int_{\rm wall}\phi'^2\,\dd\xi=\sigma$ gives
\begin{equation}
f_{\rm in}-f_{\rm out}=\frac{\sigma}{2}
\quad\Longleftrightarrow\quad
c_t-c_f=\frac{\sigma}{2}\rho_w,\qquad
c_{t,f}=\sqrt{1+H_{t,f}^2\rho_w^2},
\label{eq:junction}
\end{equation}
where ``in'' and ``out'' refer to the true- and false-vacuum sides and $c_{t,f}=\rho'$ evaluated there; $\rho_w$ is the areal radius of the wall. Because $f'<0$ is exact, the ordering of the two sides is forced; no convention can reverse it. The same relation follows from the Israel junction condition \cite{Israel1966}: with $K_{ab}=fh_{ab}$ on each side, $S_{ab}=-\sigma h_{ab}$ and the jump defined as $[X]\equiv X_{\rm out}-X_{\rm in}$ with $[K]=h^{ab}[K_{ab}]$, the relation $[K_{ab}]-h_{ab}[K]=-S_{ab}$ reproduces equation~\eqref{eq:junction}. The coefficient $\tfrac12$ is the one appropriate to the normalisation $8\pi G=1$ used throughout.

\subsection{Closed-form solution and sharp threshold}

Set $u=\rho_w^{-2}$, $A=\sqrt{u+H_t^2}$ and $B=\sqrt{u+H_f^2}$. Then $A-B=\sigma/2$ and $A^2-B^2=H_t^2-H_f^2=\varepsilon/3$, so $A+B=2/R_0$ with $R_0=3\sigma/\varepsilon$ the flat-space TW radius. Solving for $u$ gives:

\begin{theorem}[Thin-wall solution and threshold]\label{thm:thinwall}
\begin{equation}
\frac{1}{\rho_w^2}=\Big(\frac{1}{R_0}-\frac{\sigma}{4}\Big)^2+\frac{V_f}{3}
=\frac{1}{R_0^2}+\frac{\sigma^2}{16}+\frac{V_f+V_t}{6}.
\label{eq:rhow}
\end{equation}
A finite-radius solution on the branch \eqref{eq:junction} exists iff $B>H_f$, i.e.
\begin{equation}
\sigma<\sigcrit=2(H_t-H_f)
\quad\Longleftrightarrow\quad
\T\equiv\frac{\sigma}{\sigcrit}<1.
\label{eq:threshold}
\end{equation}
At $\T=1$ the radius diverges; for $\T>1$ there is no finite-radius stationary solution in this description.
\end{theorem}

The critical-tension condition in Eq.~\eqref{eq:threshold} is the TW gravitational bound for an AdS-to-AdS transition.
Its relation to more general gravitational quenching bounds has been studied by Masoumi, Paban and Weinberg
\cite{MasoumiPabanWeinberg2018}. Their work also identifies the limiting behaviour in which the bounce radius diverges and a static planar domain-wall emerges. A distinct TW regime, in which the scale factor changes appreciably across the wall, was studied in their earlier work on transitions from a Minkowski false vacuum to an AdS true vacuum \cite{MasoumiPabanWeinberg2016}. The latter analysis is relevant to the broader TW context, although its principal setting differs from the AdS-to-AdS boundary-value problem considered here.

Several limits check \eqref{eq:rhow} (all verified numerically). In the weak-curvature limit $\bar H R_0=\T\to0$ -- equivalently, restoring $\kappa$ as in Remark~\ref{rem:kappa} and letting $\kappa\to0$ -- the radius approaches the flat-space value $R_0$. For dS$\to$Minkowski, \eqref{eq:rhow} reduces to $\rho_w=R_0/[1+(R_0H_f/2)^2]$. For nearly degenerate AdS vacua, $\rho_w\simeq R_0/\sqrt{1-\bar H^2R_0^2}>R_0$, the correction being $O((H_t-H_f)^2)$. Within the TW approximation, AdS curvature therefore inflates the bubble relative to flat space, whereas the dS effect reduces it.

\subsection{Dimensionless form, critical tension and wall prescriptions}
\label{sec:prescriptions}

With $y=\rho_w/L_t$ and $\alpha=L_t/L_f$, \eqref{eq:junction} becomes
\begin{equation}
h(y)=\frac{\sigma L_t}{2},\qquad
h(y)=\frac{\sqrt{1+y^2}-\sqrt{1+\alpha^2y^2}}{y},
\label{eq:dimensionless-junction}
\end{equation}
where $h(0)=0$ and $h(\infty)=1-\alpha\simeq0.01349$ for the reference model. Since $h$ increases monotonically from $0$ to $1-\alpha$ (checked numerically), the junction condition has a solution only for $\sigma L_t/2<1-\alpha$, giving an independent derivation of the threshold:
\begin{equation}
\sigcrit=\frac{2(1-\alpha)}{L_t}=2(H_t-H_f)\simeq0.02780,
\label{eq:dimensionless-critical}
\end{equation}
in agreement with \eqref{eq:threshold}.

\begin{remark}[Normalisation of the critical tension]\label{st:sigmacrit}
The coefficient $\tfrac12$ in \eqref{eq:junction} is fixed by the Israel relation in the normalisation $\kappa=1$; it is not a free parameter. The critical tension is therefore $\sigcrit=2(H_t-H_f)\simeq0.02780$, twice the difference of the inverse AdS radii. It should not be confused with the vacuum-energy difference divided by three: since $\varepsilon/3=H_t^2-H_f^2=\bar H\,\sigcrit$ (Remark~\ref{rem:relation}), the latter is a difference of \emph{squares} and exceeds $\sigcrit$ by the factor $\bar H\simeq1.02360$, i.e.\ about $2.4\%$. The two are numerically close whenever the vacua are nearly degenerate, so the distinction matters at the precision quoted here.
\end{remark}

Three prescriptions are used to characterise the wall tension. They have distinct mathematical status and must not be identified with one another:
\begin{itemize}
\item $\sigma_-\simeq0.32127$ is the rigorous lower bound of Section~\ref{sec:general}, independent of any wall profile or auxiliary
potential. Only this quantity enters the non-existence criterion. \item $\sigma_+\simeq0.55947$ is the auxiliary upper-bound integral of Theorem~\ref{thm:twosided}. It is not, in general, the physical tension of a wall solution. \item $\sigdeg\simeq0.44077$ is a symmetric tilt-removal estimate. It is not a rigorous bound, but approximates the actual wall tension of the genuine bounces
(Section~\ref{sec:bounces}).
\end{itemize}
For the third prescription, set
\begin{equation}
V_{\rm deg}(\phi)=V(\phi)+\mu(\phi-\phf),\qquad
\mu=\frac{V_f-V_t}{\pht-\phf}\simeq0.07405,
\label{eq:Vdeg}
\end{equation}
so that $V_{\rm deg}(\phf)=V_{\rm deg}(\pht)=V_f$, and
\begin{equation}
\sigdeg=\int_{\phf}^{x_1}\sqrt{2[V_{\rm deg}-V_f]}\,\dd\phi\simeq0.44077,
\label{eq:sigmadeg}
\end{equation}
where $x_1\simeq0.76320$ is the first root of $V_{\rm deg}-V_f$ beyond $\phf$. The upper limit is $x_1$ rather than $\pht$ because the added linear term shifts the stationary points: $V_{\rm deg}'(\phf)=V_{\rm deg}'(\pht)=\mu\ne0$, so neither endpoint remains an extremum and $V_{\rm deg}<V_f$ on $(x_1,\pht)$. Consequently $\sigdeg$ is a symmetric \emph{estimate}, not the exact tension of a degenerate
pair of vacua and must always be quoted together with \eqref{eq:Vdeg}. One finds $\sigma_-<\sigdeg<\sigma_+$, and all three exceed $\sigcrit$ by more than an order of magnitude.

\subsection{Action and threshold divergence}

Evaluating \eqref{eq:onshell} on the two AdS regions cut at the same areal radius, subtracting the pure false-vacuum action and adding the wall contribution $\sigma A_3=2\pi^2\sigma\rho_w^3$ (with $A_3=2\pi^2\rho_w^3$ the area of the wall $S^3$), one obtains
\begin{equation}
B_{\rm thin}=2\pi^2\sigma\rho_w^3
+4\pi^2\big[L_f^2(c_f^3-1)-L_t^2(c_t^3-1)\big].
\label{eq:Bthin}
\end{equation}
Two validations confirm \eqref{eq:Bthin}: $\dd B_{\rm thin}/\dd\rho_w=0$ reproduces \eqref{eq:junction} (checked to $10^{-47}$), which is an independent test of the relative signs and normalisation; and the flat limit gives $B_{\rm flat}(\rho)=2\pi^2\sigma\rho^3-\tfrac12\pi^2\varepsilon\rho^4$, stationary at $\rho=R_0$ with $B_{\rm flat}(R_0)=27\pi^2\sigma^4/(2\varepsilon^3)$. For $\T>1$, the derivative is positive for all $\rho_w$: no stationary point exists. Verification details are collected in Appendix~\ref{Appendix.G}.

Near threshold, with $\delta\equiv1-\T$ and $0<\delta\ll1$, \eqref{eq:rhow} gives $u\simeq2\delta H_tH_f$ and
\begin{equation}
\rho_w\simeq[2(1-\T)H_tH_f]^{-1/2}.
\label{eq:rho-threshold}
\end{equation}
Substitution into \eqref{eq:Bthin} yields
\begin{equation}
B_{\rm thin}\simeq\frac{2\sqrt2\,\pi^2(H_t-H_f)}{(H_tH_f)^{3/2}}
(1-\T)^{-1/2}+4\pi^2(L_t^2-L_f^2).
\label{eq:thresholdasym}
\end{equation}
Both the cubic and the linear terms in the large-$\rho_w$ expansion contribute at order $\delta^{-1/2}$ and must be retained together; dropping either gives the wrong sign (Appendix~\ref{Appendix.D}). Radius and action diverge with exponent $-1/2$: within the TW description, the channel closes continuously at $\T=1$.

\subsection{Scaling law and the thick-wall caveat}

The critical-tension ratio can be written as
\begin{equation}
\T=\frac{\sigma}{2(H_t-H_f)}=R_0\bar H=\frac{R_0}{\bar L},
\qquad \bar H=\frac{H_t+H_f}{2},\qquad \bar L=\frac{1}{\bar H},
\label{eq:T-scaling}
\end{equation}
which makes explicit the competition between the flat-space bubble radius and the AdS curvature scale. To display the dependence on the field excursion and the shape of the potential, define $\mathcal{V}=|V_f|$, $\Phi=\pht-\phf$, $v(x)=V(\phf+\Phi x)/\mathcal{V}$ on $0\le x\le1$, $\Delta v=v(0)-v(1)$, $s=\int_0^1\sqrt{v(x)-v(1)}\,\dd x$ and $\bar h=\bar H/H_f$. For the upper-bound prescription $\sigma=\sigma_+$,
\begin{equation}
\T_+=\frac{\Delta\phi}{\Mp}\,\mathcal{S},\qquad
\mathcal{S}=\frac{\sqrt6\,s\,\bar h}{\Delta v},
\label{eq:scaling-S}
\end{equation}
where $\Mp$ is the reduced Planck mass, equal to unity for $\kappa=1$, so $\Delta\phi\equiv\pht-\phf=\Phi$ for $\Mp=1$; the ratio is written explicitly to display the dependence on the field range. Computed values are $s\simeq0.19487$, $\bar h\simeq1.00684$, $\Delta v\simeq0.02753$ and $\mathcal{S}\simeq17.45563$, so $\T_+<1$ requires $\Delta\phi/\Mp<1/\mathcal{S}\simeq0.05729$; as a consistency check
$\Phi\mathcal{S}\simeq20.12472=\T_+$. This is a scaling statement tied to the $\sigma_+$ prescription, not an independent existence criterion: $\T_+<1$ does not by itself establish the existence of a bounce.\footnote{Alternative approaches to the description of thick-wall bounces, including formulations based on decomposing the bounce into concentric shells, have also been developed \cite{Espinosa2023}. The present criterion is different in that it provides a potential-dependent lower bound on the integrated scalar gradient and uses it to exclude regular solutions.} 

Since $\mathcal{S}\propto1/\Delta v$, reducing the energy splitting at fixed dimensionless shape parameters increases this ratio, so near-degeneracy makes the TW AdS condition harder to satisfy -- opposite to the flat-space intuition. Moreover $\T$ is invariant under an overall rescaling $V\to\zeta V$ at fixed $\kappa$, because both $\sigma$ and $H_t-H_f$ scale as $\sqrt\zeta$; the obstruction measured by $\T$ is therefore a property of the shape of $V$, not of its overall energy scale.

For the reference model, $R_0\in[11.29006,19.66082]$ (from $\sigma_\mp$), while $\bar L\simeq0.97695$. The characteristic wall thickness is
\begin{equation}
\delta_w\equiv\bigl|V''(\phtop)\bigr|^{-1/2}\simeq0.71154,\qquad
\frac{\delta_w}{\bar L}\simeq0.72833.
\label{eq:wall-thickness}
\end{equation}
This ratio is not small: the reference model is \emph{not} in the TW regime on the curvature scale, so the TW formulas should not be applied to it as quantitative predictions. This is precisely why the exact bounds of Section~\ref{sec:general} are needed.

\subsection{Controlled threshold family}\label{sec:family}

Define $V_c(\phi)\equiv V(\phi/c)$. The field rescaling leaves the vacuum energies and AdS radii unchanged, while rescaling the field excursion and the wall thickness; exactly,
\begin{equation}
\sigma_{\pm,c}=c\,\sigma_\pm,\quad\varepsilon_c=\varepsilon,\quad
H_{t,c}=H_t,\quad H_{f,c}=H_f,\quad
\delta_{w,c}=c\,\delta_w,\quad\T_c=c\,\T.
\label{eq:family-scaling}
\end{equation}
The two-sided bound of Theorem~\ref{thm:twosided}, therefore, gives a rigorous exclusion for
\begin{equation}
c>\frac{1}{\T_-}\simeq0.08653.
\label{eq:c-exclusion}
\end{equation}
For $c<c_*\equiv1/\T_+\simeq0.04969$ both bounding prescriptions lie below the TW critical value. This removes the obstruction associated with these bounds, but does not by itself prove the existence of a bounce; the numerical construction of genuine solutions is carried out in Section~\ref{sec:bounces}. The auxiliary tilt-removal prescription gives $\T_{\rm wall}\simeq c\,\sigdeg/\sigcrit\simeq15.85514\,c$, and setting this estimate to unity suggests $c_{\rm th}\simeq\sigcrit/\sigdeg\simeq0.06307$ --- an estimate from the closed form, not a theorem or a numerically established threshold. The thickness scales as $\delta_{w,c}/\bar L\simeq0.72833\,c$, so it becomes small on the curvature scale as $c$ decreases; the second TW indicator $\delta_{w,c}/\rho_w$ is listed in Table~\ref{tab:cfamily}.

\begin{table}[ht]
\centering
\caption{TW predictions from \eqref{eq:rhow} and \eqref{eq:Bthin} for
$V_c(\phi)=V(\phi/c)$ with the upper-bound prescription $\sigma=c\,\sigma_+$.
These are predictions of the TW model, not solutions of the full field
equations, and they \emph{overestimate} the genuine bounces of
Section~\ref{sec:bounces} (e.g.\ $\rho_w\simeq2.08616$ here versus $0.99900$
numerically at $c=0.045$); with the actual tension, the closed form agrees to
$0.13\%$.}
\label{tab:cfamily}
\begin{tabular}{ccccc}
\toprule
$c$ & $\T_c$ & $\rho_w$ & $B_{\rm thin}$ & $\delta_{w,c}/\rho_w$\\
\midrule
$0.010$ & $0.20125$ & $0.20071$ & $2.1865\times10^{-4}$ & $0.03545$\\
$0.020$ & $0.40249$ & $0.42955$ & $3.9984\times10^{-3}$ & $0.03313$\\
$0.030$ & $0.60374$ & $0.73989$ & $0.02640$ & $0.02885$\\
$0.040$ & $0.80499$ & $1.32557$ & $0.14266$ & $0.02147$\\
$0.045$ & $0.90561$ & $2.08616$ & $0.40015$ & $0.01535$\\
$0.049$ & $0.98611$ & $5.80065$ & $2.14254$ & $0.00601$\\
$c_*$ & $1$ & $\infty$ & $\infty$ & $0$\\
\bottomrule
\end{tabular}
\end{table}

At $c=0.049$, the exact TW radius $5.80065$ and the near-threshold estimate \eqref{eq:rho-threshold}, $[2(1-\T_c)H_tH_f]^{-1/2}\simeq5.86189$, agree to $1.06\%$, consistent with the exponent $-1/2$. Two scaling laws follow: $B_{\rm thin}(c)\simeq2.10\times10^4c^4$ for $\T_c\ll1$ in the $\sigma=c\,\sigma_+$ prescription (coefficient $2.1016\times10^4$ extracted at $c=0.002$; replacing $\sigma_+$ by $\sigdeg$ gives $\simeq8.09\times10^3$, so these coefficients are prescription-dependent), and $B_{\rm thin},\rho_w\propto(1-\T_c)^{-1/2}$ near threshold. The flat-space expression $27\pi^2\sigma_+^4/(2\varepsilon^3)\simeq20982.12$ is not physically applicable to the reference model, for which $\T_+\gg1$.

\subsection{Other pairs of extrema}

For completeness, we list diagnostic tension ratios for the other pairs of stationary points. Here $\sigma$ is the integral of $\sqrt{2(V-V_{\rm low})}$ between the two selected points, $V_{\rm low}$ the lower of their two potential values and $\sigcrit=2|H_a-H_b|$ is formed from the corresponding curvature scales. The barrier maximum is not a vacuum in the sense of Section~\ref{sec:model}, so the entries involving $\phtop$ do not describe vacuum-to-vacuum transitions and their ratios are not CdL existence criteria; they are included only as diagnostic comparisons. Every ratio exceeds one, so even if the TW approximation were applicable to these transitions, none would admit a TW bounce.

\begin{table}[ht]
\centering
\caption{Diagnostic tension ratios for pairs of stationary points. Only the
false- to true-vacuum pair has the interpretation of a vacuum-transition
threshold. Ratios are quoted to three decimals, at which precision they agree
with the rounded entries shown.}
\label{tab:pairs}
\begin{tabular}{lcccc}
\toprule
Pair & $\varepsilon$ & $\sigcrit$ & $\sigma$ & $\sigma/\sigcrit$\\
\midrule
$\phf\to\pht$ & $0.08537$ & $0.02780$ & $0.55947$ & $20.125$\\
$\phtop\to\phf$ & $0.12604$ & $0.04175$ & $0.17343$ & $4.154$\\
$\phtop\to\pht$ & $0.21141$ & $0.06955$ & $0.27548$ & $3.961$\\
\bottomrule
\end{tabular}
\end{table}

%=====================================================================
\section{Two global necessary conditions} \label{sec:identities}

Equation \eqref{eq:scalar} can be written as
\begin{equation}
(\rho^3\phi')'=\rho^3V'(\phi).
\label{eq:divergence}
\end{equation}
For the fast mode, $\rho^3\phi'\sim e^{(3-\Delta_+)\xi/L_f}\to0$, because $3-\Delta_+=-0.89483655<0$. Integrating \eqref{eq:divergence}, and then multiplying by $(\phi-\phf)$ and integrating by parts, gives
\begin{equation}
\int_0^\infty\rho^3V'(\phi)\dd\xi=0,\qquad
\int_0^\infty\rho^3\big[\phi'^2+(\phi-\phf)V'(\phi)\big]\dd\xi=0.
\label{eq:identities}
\end{equation}
At a finite cutoff $X$, the first integral equals the boundary term $B_0(X)=\rho^3(X)\phi'(X)$ and the second equals $[\rho^3\phi'(\phi-\phf)]_0^X$ (both verified to $10^{-14}$ on trajectories, Section~\ref{sec:identities-test}). They are nonlocal diagnostics: a trajectory whose boundary term does not tend to zero cannot represent an admissible bounce. They are not by themselves a no-go theorem, since the sign of $(\phi-\phf)V'$ is not fixed.

%=====================================================================
\section{Numerical diagnostics} \label{sec:numerics}

Since non-existence is proved analytically in Section~\ref{sec:proof}, the numerical analysis serves as a set of consistency checks and as a test of the threshold predictions. It addresses three questions: whether the field equations and the exact identities are implemented correctly, whether any nontrivial solution can be found by direct search and whether the exclusion is robust under perturbations of the potential. A finite numerical scan cannot, by itself, verify the asymptotic fast fall-off required by (H2); this
limitation is noted where relevant. Solver settings are collected in Appendix~\ref{Appendix.F} and solver-dependent quantities are quoted together with the settings used.

We proceed as follows. Section~\ref{sec:scans} reports the shooting scans and their classification; Section~\ref{sec:turning} audits monotonicity; Section~\ref{sec:boundary} examines the stability of the classification boundary; Section~\ref{sec:identities-test} verifies the exact identities on numerical trajectories; Section~\ref{sec:colloc} searches for nontrivial branches by collocation; Section~\ref{sec:linearised} analyses the linearised flow near the barrier top; and Section~\ref{sec:audit} applies the criterion
to two families of neighbouring potentials. Section~\ref{sec:accept} collects the acceptance criteria applied to the genuine bounces of
Section~\ref{sec:bounces}.

\subsection{Formulation}\label{sec:formulation}

We evolve the scalar equation \eqref{eq:scalar} together with the second-order Einstein equation \eqref{eq:rho}, while monitoring the Einstein constraint \eqref{eq:constraint} independently. The constraint residual is
\begin{equation}
\mathcal{C}=\rho'^2-1-\frac{\rho^2}{3}\Big(\tfrac12\phi'^2-V(\phi)\Big),
\label{eq:numerical-constraint}
\end{equation}
and we use the normalised residual
\begin{equation}
\mathcal{C}_{\rm norm}=\frac{|\mathcal{C}|}
{1+\rho'^2+\big|\frac{\rho^2}{3}(\tfrac12\phi'^2-V(\phi))\big|}.
\label{eq:numerical-constraint-norm}
\end{equation}
Because $\mathcal{C}'\equiv0$ on the exact flow (Appendix~\ref{Appendix.A}), the constraint is conserved analytically; any nonzero value is therefore pure numerical error, which makes $\mathcal{C}$ an \emph{independent} diagnostic that is monitored rather than imposed. Integrations start at $\xi_0=10^{-3}$ from the regular-centre expansions \eqref{eq:expansion}. The two finite-domain versions of the global identities \eqref{eq:identities},
\begin{equation}
I_0(X)=\int_0^X\rho^3V'(\phi)\,\dd\xi,\qquad
I_1(X)=\int_0^X\rho^3\big[\phi'^2+(\phi-\phf)V'(\phi)\big]\dd\xi,
\label{eq:numerical-I01}
\end{equation}
are accumulated as auxiliary state variables. For an admissible bounce, both infinite-domain integrals vanish, provided the boundary terms vanish as required by the fast fall-off.

\subsection{Scans and classification}\label{sec:scans}

Two scans over the central value $\phi_0$ were performed: the first samples $[a,b]$ with $401$ equally spaced values, the second $[0.25,1.00]$ with $562$. The classification is summarised in Table~\ref{tab:scans}.

\begin{table}[ht]
\centering
\caption{Computed shooting scans. ``Reached'' means the trajectory arrived at
the finite endpoint $X$ without triggering the stopping condition $\phi=3$;
``Terminated'' means the stopping condition was triggered first. Neither
label, on its own, establishes that a trajectory satisfies the asymptotic
boundary condition (H2). ``Accepted'' means a nontrivial bounce satisfying
(H1)--(H2) and the criteria of Table~\ref{tab:accept} was found.}
\label{tab:scans}
\begin{tabular}{lccccc}
\toprule
Central-value range & Samples & $X$ & Reached & Terminated & Accepted\\
\midrule
$[a,b]=[0.55178,0.97224]$ & 401 & 15 & 236 & 165 & 0\\
$[0.25,1.00]$ & 562 & 12 & 411 & 151 & 0\\
\bottomrule
\end{tabular}
\end{table}

Both count sets were reproduced exactly. \emph{No trajectory was accepted:} none of the $963$ sampled central values produced a solution satisfying both the regular-centre conditions and the false-vacuum boundary condition (H2). The ``Reached'' trajectories approach the barrier value $\phtop$ (Table~\ref{tab:traj}), not $\phf$, consistent with the non-existence theorem.

\begin{remark}[Two constraint diagnostics must not be conflated]\label{st:cnorm}
The \emph{endpoint} value $\mathcal{C}_{\rm norm}(X)$ and the \emph{whole-trajectory maximum} $\max_\xi\mathcal{C}_{\rm norm}$ are different quantities and need not be comparable. For the $401$-sample scan, the endpoint residuals are $5.6\times10^{-16}$ (reaching) and $4.5\times10^{-11}$ (all) at maximum step $0.05$, and $7.9\times10^{-16}$ and $4.7\times10^{-11}$ at maximum step $0.02$. The whole-trajectory maxima at maximum step $0.02$ are $4.7184\times10^{-14}$ (reaching, attained at sample index $214$, $\phi_0=0.7767248061$) and $9.0579\times10^{-9}$ (all, index $243$, $\phi_0=0.8072079625$). Solver-version differences in these residuals are at the $0.1\%$ level and do not affect any conclusion.
\end{remark}

The boundary terms of the global identities provide a separate diagnostic. For an admissible bounce, the term $B_0(X)=\rho^3(X)\phi'(X)$ must tend to zero as $X\to\infty$ (Lemma~\ref{lem:energy} and the fast-mode analysis of Section~\ref{sec:setup}). The computed values,
\begin{equation}
\begin{split}
\text{401 at }X=15:\quad
&|B_0|_{\min}=2.75\times10^{12}\ \text{over }[a,b],\\
\text{401 at }X=12:\quad
&|B_0|_{\min}=6.84\times10^{9}\ \text{over }[a,b],\\
\text{562 at }X=12:\quad
&|B_0|_{\min}=1.04\times10^{9},
\end{split}
\end{equation}
are enormous: they show that none of the reaching trajectories satisfies the required asymptotic decay, and that all are contaminated by the growing mode $e^{-\Delta_-\xi/L_f}$. The accumulated integrals \eqref{eq:numerical-I01} likewise remain far from zero:
\begin{equation}
\begin{split}
\text{401 at }X=15:\quad
&I_0\in[-3.16\times10^{15},-2.75\times10^{12}],\\
&I_1\in[-1.64\times10^{15},-1.43\times10^{12}];\\[1mm]
\text{562 at }X=12:\quad
&I_0\in[-2.59\times10^{12},-1.04\times10^{9}],\\
&I_1\in[-1.36\times10^{12},-5.41\times10^{8}].
\end{split}
\label{eq:numerical-integral-ranges}
\end{equation}
Reaching $X$ does not show approach to $\phf$, and reaching $\phi=3$ is a stopping criterion, not a demonstrated singularity.

\begin{remark}[Sampling sensitivity of the boundary term]\label{st:sampling}
The identity boundary term $|B_0|$ is sampling-sensitive near the classification boundary, because it varies by orders of magnitude over a narrow range of $\phi_0$. With spacing $0.75/561=1.337\times10^{-3}$, the nearest sample below $0.7991498432$ lies at $0.798146$; its value of $|B_0|$ characterises that sample, not the boundary itself. Integral ranges obtained from a different sampling window therefore need not agree, or even share a sign. The classification counts $562/411/151$ on $[0.25,1.00]$, by contrast, are sampling-independent and exactly reproducible.
\end{remark}

\begin{table}[ht]
\centering
\caption{Representative computed trajectories at $\xi=10$. Finite-radius data,
not asymptotic fits. Trajectories on the reaching side of the classification
boundary approach the barrier value $\phtop$, not $\phf$.}
\label{tab:traj}
\begin{tabular}{rcc}
\toprule
$\phi_0$ & $\phi(10)$ & $\phi'(10)$\\
\midrule
$0.552780135$ & $0.167087063464$ & $-9.9867\times10^{-5}$\\
$0.600000000$ & $0.167116984709$ & $-1.2944\times10^{-4}$\\
$0.650000000$ & $0.167167270897$ & $-1.7915\times10^{-4}$\\
$0.700000000$ & $0.167264472853$ & $-2.7527\times10^{-4}$\\
$0.740000000$ & $0.167453240905$ & $-4.6199\times10^{-4}$\\
$0.760000000$ & $0.167684822095$ & $-6.9116\times10^{-4}$\\
$0.780000000$ & $0.168373507844$ & $-1.3731\times10^{-3}$\\
$0.790000000$ & $0.169781936862$ & $-2.7682\times10^{-3}$\\
$0.795000000$ & $0.172882637918$ & $-5.8362\times10^{-3}$\\
$0.799000000$ & $0.287875517054$ & $-1.0138\times10^{-1}$\\
$0.799140000$ & $0.691378747338$ & $-9.3923\times10^{-2}$\\
$0.799150000$ & $0.862340146717$ & $+7.3520\times10^{-2}$\\
\bottomrule
\end{tabular}
\end{table}

\subsection{Turning and repeated-crossing audit}\label{sec:turning}

An audit of all $401$ central values, monitoring sign changes of $\phi'$ (with $|\phi'|>10^{-9}$ to suppress numerical noise) and crossings of $\phf$, found
\begin{equation}
N_{\rm turning}=0,\qquad N_{\rm sign\ changes}=0,\qquad
N_{\rm multi\text{-}crossing}=0,
\end{equation}
as required by Lemma~\ref{lem:mono}. Here $N_{\rm turning}$ counts sign changes of $\phi'$, $N_{\rm sign\ changes}$ counts those exceeding the noise threshold and $N_{\rm multi\text{-}crossing}$ counts trajectories crossing $\phf$ more than once. This is a finite-resolution statement about the sampled window, not a proof that no oscillatory branch exists anywhere in the space of initial data.

\subsection{Stability of the classification boundary}\label{sec:boundary}

To test whether the boundary between terminated and reaching trajectories could be interpreted as a physical critical central value, the bisection was repeated for several endpoints and stopping thresholds. For cutoff $\phi=3$, the boundary is $0.7991498432$ at $X=12$, $0.7991470713$ at $X=15$ and $0.7991469541$ at $X=18$; at $X=15$ it is $0.7991470661$ for cutoff $2.5$ and $0.7991470741$ for cutoff $3.5$. All six values were reproduced to the ten decimals shown. Their dependence on $X$ and on the cutoff shows that this boundary is a feature of the finite-domain numerical classification, not a physical critical central value or a demonstrated bifurcation. Physically, it separates trajectories that overshoot into the true-vacuum region from those that settle near the barrier top; its location shifts because the settling time grows as $\phi_0$ approaches the separatrix.

\subsection{Exact identities on trajectories}\label{sec:identities-test}

For $\phi_0\in\{0.60,0.75,0.79\}$ and $X\in\{4,8\}$, the finite-interval forms of the exact identities were tested on DOP853 solutions
($\mathrm{rtol}=10^{-13}$). The results are:

\begin{table}[ht]
\centering
\caption{Finite-interval identity tests on numerical trajectories.}
\label{tab:identity-tests}
\begin{tabular}{lcc}
\toprule
Test & Max error & Status\\
\midrule
Energy balance: $E(X)-E(\xi_0)=-\int3f\phi'^2$ & $4.5\times10^{-15}$ & pass\\
Expansion identity: $f(\xi_0)-f(X)=\int(\rho^{-2}+\tfrac12\phi'^2)$ & $2.4\times10^{-13}$ & pass\\
Divergence identity: $\rho^3\phi'(X)=\int\rho^3V'$ & $5.2\times10^{-14}$ & pass\\
Integrated identity \eqref{eq:identities} (finite-$X$ form) & $5.2\times10^{-14}$ & pass\\
Constraint $\mathcal{C}_{\rm norm}$ & $3.2\times10^{-16}$ & pass\\
\bottomrule
\end{tabular}
\end{table}

All tests pass. This validates the machinery used in the proofs on actual solutions of the model; the infinite-interval identity is tested on genuine bounces in Section~\ref{sec:bounces}.

\subsection{Boundary-value (collocation) test}\label{sec:colloc}

The system for $(\phi,\phi',\rho,\rho')$ on $[10^{-3},X]$ with regular-centre expansions and the Robin condition \eqref{eq:robin} at $X$ was solved with collocation (\texttt{scipy.integrate.solve\_bvp}, tolerance $10^{-8}$, $4001$ initial nodes) from six initial guesses (homogeneous, linear, two tanh walls, near-barrier, quadratic bubble) and $X=6,8,10,12$: $21$ of the $24$ runs converged; the three non-convergent runs are all the near-barrier guess at $X\ge8$. Every converged run returned the homogeneous false vacuum, with
$\max|\phi-\phf|\le4.6\times10^{-10}$ and $\max\mathcal{C}_{\rm norm}\le5.4\times10^{-11}$. No nonhomogeneous branch was
found. This finite search is a numerical diagnostic, not a proof of non-existence; the latter follows from the analytical theorem.

\begin{remark}[Resolution and centre consistency]\label{st:colloc}
The constraint is \emph{not} imposed in this test; monitoring it, not merely the ODE residual, is essential because a small defect is amplified by $\rho^2\sim e^{2X/L}$ (Appendix~\ref{Appendix.A}). Two requirements must be met for the outcome to be meaningful: the mesh must resolve the wall and the centre conditions must match the Taylor expansion \eqref{eq:expansion} to the order used. Under-resolved or centre-inconsistent setups can return cutoff-dependent profiles with $\max\mathcal{C}_{\rm norm}$ orders of magnitude above the values quoted here; such profiles are numerical artefacts, not solutions. With $4001$ nodes and Taylor-consistent centre data, the outcome is stable, and a coarser run with $200$ nodes and $\rho'(\xi_0)=1$ likewise returns the homogeneous false vacuum ($\max|\phi-\phf|\le4\times10^{-10}$, $\max\mathcal{C}_{\rm norm}\simeq5\times10^{-7}$). The larger residual in this coarser run illustrates why constraint monitoring is necessary even when the scalar profile appears converged.
\end{remark}

\subsection{Linearised dynamics near the barrier top}\label{sec:linearised}

The constant configuration $\phi=\phtop$ has $f_{\rm top}=1/L_{\rm top}=0.99576866$ (Appendix~\ref{Appendix.B}). Linearising,
\begin{equation}
\delta\phi''+3f_{\rm top}\delta\phi'=V''(\phtop)\delta\phi,
\end{equation}
\begin{equation}
\lambda_{1,2}=\frac{-3f_{\rm top}\pm\sqrt{9f_{\rm top}^2+4V''(\phtop)}}{2},
\end{equation}
giving $\lambda_1=-0.987860926$ and $\lambda_2=-1.999445052$. Both are negative, so perturbations decay without oscillation: the approach is overdamped. The less negative root $\lambda_1$ governs the slow approach to the barrier; the more negative root $\lambda_2$ corresponds to a rapidly decaying transient. This explains why a range of regular-centre trajectories approach the barrier value over a long but finite radial interval. It is a local statement about the radial flow, not evidence that those trajectories satisfy the false-vacuum boundary condition. In Lorentzian signature, the same configuration is BF stable (Section~\ref{sec:HM}); the Euclidean attractor must not be read as an instability.

\subsection{Neighbouring-potential audits}\label{sec:audit}

We finally tested the potential-only exclusion criterion on two finite families of neighbouring quartic potentials. These computations examine the robustness of the criterion under changes of the potential parameters; they do not constitute an exhaustive survey of the space of quartic potentials.

\paragraph{Family A ($45$ models).}
Corollary~\ref{cor:criterion} was applied to the explicit family
\begin{equation}
%V=-3-\frac58\phi^2-B\,\frac{3}{\sqrt6}\phi^3+C\,\frac32\phi^4-D\,F\phi,
V=-3-\frac58\phi^2-b_3\,\frac{3}{\sqrt6}\phi^3+b_4\,\frac32\phi^4-b_1\,F\phi,
\end{equation}
%with $B\in\{0.8,0.9,1,1.1,1.2\}$, $C\in\{0.8,1,1.2\}$, $D\in\{0.9,1,1.1\}$ ($45$ models; the reference is $B=C=D=1$).
with $b_3\in\{0.8,0.9,1,1.1,1.2\}$, $b_4\in\{0.8,1,1.2\}$, $b_1\in\{0.9,1,1.1\}$ ($45$ models; the reference is $b_3=b_4=b_1=1$). All $45$ have three real extrema with two AdS minima and $V_t<V_f<V_{\rm top}<0$, the false vacuum being the \emph{higher-energy} minimum; in $10$ of them, it lies to the right of the barrier top. For all $45$, one finds $\T_->1$, with
\begin{equation}
1.3418\le\T_-\le3890.5572\qquad(\text{reference: }\T_-=11.5565).
\end{equation}
The minimum is attained at $(b_3,b_4,b_1)=(1.2,0.8,0.9)$ and the maximum at $(1.0,1.2,1.0)$.
%The minimum is attained at $(B,C,D)=(1.2,0.8,0.9)$ and the maximum at $(1.0,1.2,1.0)$.

\begin{remark}[Identifying the false vacuum]\label{st:labA}
The false vacuum must be identified by \emph{energy}, not by position on the field axis: it is the higher-energy of the two minima. In ten members of the Family A grid, the higher minimum lies to the right of the barrier top, and a position-based filter would discard these mirrored-orientation models as inadmissible, reporting $35$ of $45$. They are physically admissible and all satisfy $\T_->1$, with $4.22\le\T_-\le138.73$, so energy-based labelling strengthens rather than weakens the exclusion. The extremal values of $\T_-$ are identical in both schemes, since the extremal models are left-oriented. The ten mirrored-orientation members are $(b_3,b_4,b_1)=(0.8,1.0,1.0)$, $(0.8,1.0,1.1)$, $(0.8,1.2,0.9)$, $(0.8,1.2,1.0)$, $(0.8,1.2,1.1)$, $(0.9,1.0,1.1)$, $(0.9,1.2,0.9)$, $(0.9,1.2,1.0)$, $(0.9,1.2,1.1)$, $(1.0,1.2,1.1)$.
%The ten mirrored-orientation members are $(B,C,D)=(0.8,1.0,1.0)$, $(0.8,1.0,1.1)$, $(0.8,1.2,0.9)$, $(0.8,1.2,1.0)$, $(0.8,1.2,1.1)$, $(0.9,1.0,1.1)$, $(0.9,1.2,0.9)$, $(0.9,1.2,1.0)$, $(0.9,1.2,1.1)$, $(1.0,1.2,1.1)$.

\end{remark}

\paragraph{Family B ($180$ models).}
A second grid in $(\Lambda,\delta,\lambda)$ with $m^2=-5/4$ and $F$ fixed,
\begin{equation}
V=\Lambda-\frac58\phi^2-\frac{\delta}{3}\phi^3+\frac{\lambda}{4}\phi^4-F\phi, \qquad\delta=d\,\frac{9}{\sqrt6},\quad\lambda=6l,
\end{equation}
was audited for $\Lambda\in\{-3.10,-3.05,-3.00,-2.95,-2.90\}$, $d\in\{0.85,0.90,0.95,1.00,1.05,1.10\}$ and $l\in\{0.90,0.95,1.00,1.05,1.10,1.15\}$ ($180$ models; the reference is $\Lambda=-3$, $d=l=1$). Energy-based labelling is used from the outset. All $180$ are structurally admissible and all satisfy $\T_->1$:
\begin{equation}
3.5832\le\T_-\le354.8404,
\end{equation}
and in $35$ of them, the false vacuum lies to the right of the barrier top. The maximum is attained at $(\Lambda,d,l)=(-3.10,0.90,1.05)$ and the minimum at $(-2.90,1.10,0.90)$.

\begin{table}[ht]
\centering
\caption{Spot check of seven models from the Family B grid. Each entry was
independently recomputed and agrees with the full grid results. The last three
models have a right-oriented false vacuum and would be discarded by a
position-based filter. Here $\chi_{\rm top}=-m_{\rm top}^2L_{\rm top}^2$ with $m_{\rm top}^2=V''(\phtop)$.}
\label{tab:auditB}
\begin{tabular}{lccc}
\toprule
$(\Lambda,\,d,\,l)$ & $\T_-$ & $\chi_{\rm top}$ & false vacuum\\
\midrule
$(-3.05,\,0.95,\,0.95)$ & $12.8621$ & $1.9256$ & left\\
$(-3.00,\,1.00,\,1.00)$ & $11.5565$ & $1.9920$ & left (reference)\\
$(-2.90,\,1.10,\,0.90)$ & $3.5832$ & $2.2236$ & left (minimum)\\
$(-3.00,\,1.00,\,1.15)$ & $60.3093$ & $1.9170$ & left\\
\midrule
$(-3.10,\,0.90,\,1.10)$ & $72.8221$ & $1.7579$ & right\\
$(-2.90,\,0.90,\,1.10)$ & $70.5075$ & $1.8803$ & right\\
$(-3.00,\,0.85,\,1.00)$ & $278.5542$ & $1.8076$ & right\\
\bottomrule
\end{tabular}
\end{table}

The reference model reproduces $\T_-=11.5564554492$ and $\chi_{\rm top}=1.9919955997$, in agreement with the independent high-precision
computation of Section~\ref{sec:proof}. The two families are complementary: Family A probes closer to threshold ($\T_-$ down to $1.34$), Family B further from it (up to $354.8$). Together, they show that the exclusion is not a fine-tuned feature of a narrow parameter window. Both are robustness checks of the criterion, not phase-boundary maps: crossing a local threshold such as $\chi_{\rm top}=9/4$ does not by itself decide global existence.

\subsection{Acceptance criteria}\label{sec:accept}

The shooting scans and collocation searches above do not produce a nontrivial bounce for the reference potential. To test the numerical framework in a setting where nontrivial solutions \emph{do} exist, we apply the same diagnostics to the genuine bounces of the rescaled family constructed in Section~\ref{sec:bounces}. Table~\ref{tab:accept} summarises the criteria and the outcomes; unless stated, tests refer to $c=0.03$ or to all six rescaled bounces.

\begin{table}[ht]
\centering
\caption{Criteria a numerical configuration should satisfy to be retained, and
the outcome for the genuine bounces of Section~\ref{sec:bounces} (tested at
$c=0.03$ unless stated).}
\label{tab:accept}
\begin{tabular}{p{0.24\linewidth}p{0.26\linewidth}p{0.38\linewidth}}
\toprule
Test & Criterion & Genuine bounces\\
\midrule
Constraint drift & $\max_\xi\mathcal{C}_{\rm norm}<10^{-10}$ &
$0.7$--$2.9\times10^{-10}$ at tolerance $10^{-7}$ (above $10^{-10}$ for five of
the six $c$); $10^{-12}$ at $10^{-9}$ ($c=0.03$)\\
Independence of start radius & $\delta\phi_0<10^{-8}$ &
$\xi_0$: $10^{-3}\to10^{-4}$: $\phi_0$ unchanged, $\int\phi'^2$ changes by
$6\times10^{-12}$ (relative)\\
Cutoff stability (Robin) & $<10^{-6}$ for $X:4\to12$ &
$\phi_0$ unchanged; $\int\phi'^2$ changes by $\le1.6\times10^{-11}$ (relative);
the wall radius moves by $\le8\times10^{-6}$ (locator resolution)\\
Lower bound (Theorem~\ref{thm:twosided}) & $\int\phi'^2\ge\sigma_{-,c}=c\sigma_-$ &
holds for all $c$\\
Upper bound (Theorem~\ref{thm:twosided}) & $\int\phi'^2\le2(H_t-H_f)$ \eqref{eq:upper-geometric}&
holds for all $c$\\
Global identities \eqref{eq:identities} & boundary term $\to0$ &
$\rho^3|\phi'|\lesssim10^{-28}$ for $\xi\ge2$ (fast mass $\sim m_f/c$)\\
Mesh stability & tolerance $10^{-7}\to10^{-9}$ &
$\phi_0$ unchanged; $\int\phi'^2$ changes by $1.3\times10^{-10}$\\
Seed independence & seed-independent & not tested (a single thin-wall initial
guess per $c$)\\
Renormalised action & finite in a specified ensemble & finite; resolved only for
$c\ge0.03$\\
\bottomrule
\end{tabular}
\end{table}

A small residual at a single cutoff is necessary but not sufficient. All criteria that were tested are met, except the stated constraint-drift level at tolerance $10^{-7}$, which is reached only after refining the tolerance (as demonstrated for $c=0.03$). Seed independence was not tested and is therefore not claimed. In particular, the genuine bounces provide a non-vacuous test of the field equations, the constraint, the global identities and the two-sided gradient bounds, and show that the framework resolves nontrivial solutions when the potential is moved into the regime where they exist.

%=====================================================================
\section{Genuine bounces in the rescaled family: a non-vacuous test} \label{sec:bounces}

A non-existence theorem is convincing only if the same machinery admits solutions when the obstruction is absent. For the rescaled family $V_c(\phi)=V(\phi/c)$, the exact TW criterion of Theorem~\ref{thm:thinwall} gives a thin-wall channel for sufficiently small $c$ (Section~\ref{sec:family}) and the two-sided bound \eqref{eq:twosided} is not violated. We therefore constructed the genuine
bounces numerically. These solutions provide a non-vacuous test of the field equations, the constraint, the exact identities and the TW formulas in a regime where nontrivial solutions exist.

\subsection{Method}

The boundary-value problem of Section~\ref{sec:colloc} was solved by collocation (\texttt{scipy.integrate.solve\_bvp}, tolerance $10^{-7}$) for the unknowns $(\phi,\phi',\rho,\rho')$ on $[10^{-3},X]$ with $X=\xi_w+6$ (where $\xi_w$ is the radial location of the wall), regular-centre expansions \eqref{eq:expansion} at the inner endpoint and the Robin condition \eqref{eq:robin} at $X$. The Einstein constraint is not imposed as an additional equation; it is monitored independently throughout the calculation.

The initial guess is a TW configuration: a tanh wall centred at the radius predicted by \eqref{eq:rhow}, using the tilt-removal tension $\sigma=c\,\sigdeg$, matched to a piecewise-AdS profile for $\rho$; the mesh is clustered at the wall. The auxiliary tension $\sigdeg$ is used only to construct the initial guess and is not imposed on the final solution; the converged profiles solve the full coupled field equations.

Shooting from the centre is impractical for this family. Near the rescaled true vacuum $\phi_{t,c}=c\pht$, the linearised scalar scale is
$\sqrt{V_c''(\phi_{t,c})}=\sqrt{V''(\pht)}/c$; placing the wall at radius $\xi_w$ therefore requires a tuning
\[
|\phi_0-\phi_{t,c}|\sim
\exp\!\Big[-\frac{\sqrt{V''(\pht)}\,\xi_w}{c}\Big],
\]
which falls below double-precision resolution for the values of $c$ considered here. Collocation avoids this fine-tuning.

\subsection{Results}

Six nontrivial solutions were obtained for $c=0.01,\dots,0.05$; they are listed in Table~\ref{tab:bounces}. Define $\sigma_{\rm num}\equiv\int_0^\infty\phi'^2\,\dd\xi$ and $\T_{\rm wall}\equiv\sigma_{\rm num}/\sigcrit$. The radius $\rho_w$ is the areal radius at the midpoint of the scalar transition. The TW columns are obtained by evaluating \eqref{eq:rhow} and \eqref{eq:Bthin} with the
\emph{measured} tension $\sigma_{\rm num}$; they are therefore a posteriori comparisons with the TW formulas, not predictions based on a prescribed tension. The action $B$ is the matched-radius renormalised action difference from \eqref{eq:onshell}: the bounce and false-vacuum actions are cut at the same areal radius before subtraction. For $c=0.01$, this difference is a small difference of large terms and is indicative only.

\begin{table}[ht]
\centering
\caption{Genuine bounces of $V_c(\phi)=V(\phi/c)$.
$\T_{\rm wall}=\int\phi'^2\,\dd\xi/\sigcrit$; $\rho_w$ is the areal radius at
the midpoint of the wall; ``thin'' denotes the closed form \eqref{eq:rhow},
\eqref{eq:Bthin} evaluated with the \emph{actual} tension
$\int\phi'^2\,\dd\xi$; $B$ is the matched-radius renormalised action
difference from \eqref{eq:onshell}. Relative deviations are
$100|X-X^{\rm thin}|/X^{\rm thin}$.
$^\dagger$For small $c$ the action is a small difference of large numbers and
is not quantitatively resolved.}
\label{tab:bounces}
\begin{tabular}{cccccccc}
\toprule
$c$ & $\T_{\rm wall}$ & $\rho_w$ & $\rho_w^{\rm thin}$ & dev.\ [\%]
& $B$ & $B^{\rm thin}$ & dev.\ [\%]\\
\midrule
$0.010$ & $0.15850$ & $0.15703$ & $0.15683$ & $0.13$
& $1.81\times10^{-4}\,^\dagger$ & $0.83\times10^{-4}$ & n/a$^\dagger$\\
$0.020$ & $0.31709$ & $0.32707$ & $0.32663$ & $0.13$
& $0.00154$ & $0.00144$ & $7.15$\\
$0.030$ & $0.47585$ & $0.52926$ & $0.52856$ & $0.13$
& $0.00859$ & $0.00844$ & $1.73$\\
$0.040$ & $0.63488$ & $0.80380$ & $0.80279$ & $0.13$
& $0.03454$ & $0.03424$ & $0.86$\\
$0.045$ & $0.71451$ & $0.99900$ & $0.99776$ & $0.12$
& $0.06647$ & $0.06599$ & $0.73$\\
$0.050$ & $0.79425$ & $1.27866$ & $1.27710$ & $0.12$
& $0.13042$ & $0.12968$ & $0.57$\\
\bottomrule
\end{tabular}
\end{table}

\paragraph{Checks on the solutions.}
For $c=0.03$ and $c=0.05$, $\phi_0\in(a_c,\phi_{t,c})$ with $0<\phi_{t,c}-\phi_0\le1.6\times10^{-13}c$ (zero within double precision at
$c=0.05$), as required by Lemma~\ref{lem:start}; here $a_c=ca$ and $\phi_{t,c}=c\pht$. The profiles satisfy $\phi'<0$ and $\phi>\phf$ throughout, in agreement with Lemma~\ref{lem:mono}; $f\ge H_f$, $\rho'\ge1$, $\rho\le\rho_t$, and $E$ is non-increasing with $E\ge-V_f$, in agreement with Lemma~\ref{lem:energy}. The dissipation identity
\[
D=\int_0^\infty3f\phi'^2\,\dd\xi=V_f-V(\phi_0)
\] (Corollary~\ref{cor:diss})
holds with relative error $\le6.2\times10^{-11}$ over all $c$ of Table~\ref{tab:bounces}, and $\max_\xi\mathcal{C}_{\rm norm}\le2.9\times10^{-10}$.

For $V_c$, the two-sided bound \eqref{eq:twosided} reads $c\,\sigma_-\le\sigma_{\rm num}\le\min\{\sigcrit,\,c\,\sigma_+\}$. For
$c=0.05$, it holds with room to spare on both sides:
\begin{equation}
0.01606=\sigma_-c\;\le\;\int_0^\infty\phi'^2\,\dd\xi=0.02208
\;\le\;\sigma_+c=0.02797,
\qquad
\int_0^\infty\phi'^2\,\dd\xi\le\sigcrit=0.02780;
\end{equation}
the sharper bound $\int\phi'^2\,\dd\xi\le2(H_0-H_f)$ with $H_0=\sqrt{-V(\phi_0)/3}$ also holds. The exact identity \eqref{eq:exact-gradient-identity}, $\tfrac12\int\phi'^2\,\dd\xi=\int(\rho_f^{-2}-\rho^{-2})\,\dd\xi$ is satisfied to relative error $\le2.8\times10^{-5}$ ($5\times10^{-6}$ at $c=0.045$), the residual being the quadrature and the use of the Taylor expansion \eqref{eq:expansion} on $\xi\in[0,0.05]$.

\paragraph{Observations.}
\begin{enumerate}
\item[(i)] $\T_{\rm wall}/c$ is nearly constant, from $15.850$ at $c=0.01$ to $15.885$ at $c=0.05$, close to $\sigdeg/\sigcrit=15.855$. Thus, the tilt-removal prescription is an accurate estimate of the effective numerical
wall integral for this family; it is not an exact identity or a general definition of the physical wall tension. The upper-bound prescription $\sigma_+$ of Table~\ref{tab:cfamily} overestimates this integral by a factor $\sigma_+/\sigdeg=1.27$ and, when inserted in the TW radius formula, overestimates the wall radius by about a factor of two at $c=0.045$.

\item[(ii)] With the measured $\sigma_{\rm num}$ inserted, the closed form \eqref{eq:rhow} reproduces $\rho_w$ to $0.12$--$0.13\%$, and \eqref{eq:Bthin} reproduces $B$ to $0.57\%$ at $c=0.05$ ($1.7\%$ at $c=0.03$). These agreements validate the junction condition, the action formula and the threshold structure on the full numerical solutions; they are numerical checks, not independent existence proofs.

\item[(iii)] The estimated threshold is $c_{\rm th}\simeq\sigcrit/\sigdeg=1/15.855\simeq0.0631$, between the guaranteed-compatible value $c_*=1/\T_+\simeq0.0497$ and the rigorous exclusion value $1/\T_-\simeq0.0865$ (Section~\ref{sec:family}); it is an
estimate from the closed form, not a theorem. Collocation did not converge at $c=0.055$ and $c=0.06$. The most likely explanation is exponential ill-conditioning of the linearised problem near threshold, but this has not been independently verified and the non-convergence does not by itself establish the absence of solutions. Consequently the divergence of $\rho_w$
and $B$ with exponent $-1/2$ is \emph{not} confirmed on exact solutions here; it rests on \eqref{eq:thresholdasym}.

\item[(iv)] At $c=1$, the potential is the reference model. By Theorem~\ref{thm:twosided}, any hypothetical bounce would need $\T_{\rm wall}\ge\T_-\simeq11.56$; the observed near-linear scaling of the family extrapolates to $15.9$, consistent with this necessary bound. This extrapolation is only a consistency observation, not evidence for a bounce at $c=1$, whose non-existence has already been established analytically.
\end{enumerate}

\begin{remark}[Sharpness of the potential-only criterion]
Items (i) and (iii) quantify Remark~\ref{rem:notsharp}: the potential-only criterion excludes rigorously for $c>0.0865$, while the actual channel closes near $c\simeq0.0631$. The slack factor is $\sigdeg/\sigma_-\simeq1.37$. This is a limitation of the \emph{criterion}, not of the theorem: the two-sided bound \eqref{eq:twosided} is satisfied on every constructed solution.
\end{remark}

\begin{figure}[ht]
\centering
%\optfig{fig2_bounce_profile.pdf}{0.97}
\includegraphics[width=0.97\linewidth]{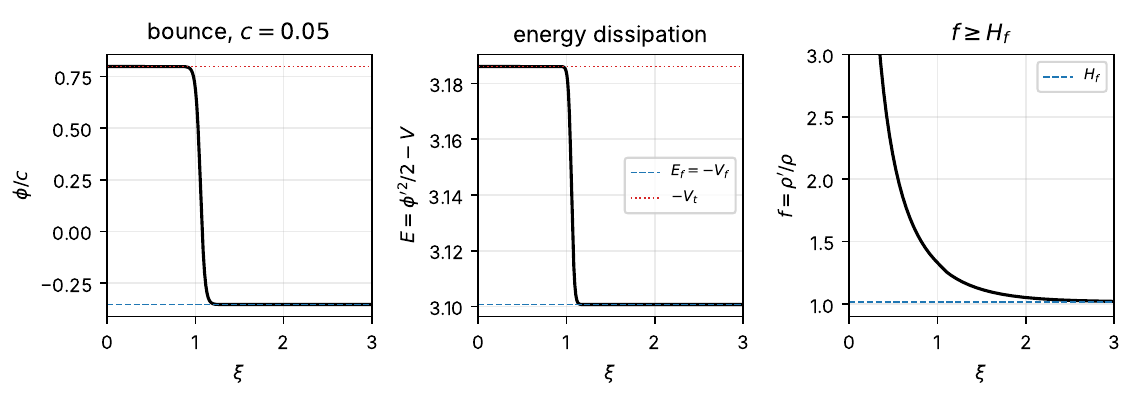}
\caption{A genuine bounce at $c=0.05$ ($\T_{\rm wall}=0.794$). Left: the
rescaled scalar profile $\phi(\xi)/c$, interpolating between the true- and
false-vacuum values. Centre: the mechanical energy $E$ decreases from
$-V(\phi_0)\simeq-V_t$ towards $-V_f$ across the wall; the total dissipation
is $D=V_f-V(\phi_0)\le\varepsilon$. Right: the expansion rate
$f=\rho'/\rho$ satisfies $f\ge H_f$ throughout.}
\label{fig:bounce}
\end{figure}

\begin{figure}[ht]
\centering
\includegraphics[width=0.97\linewidth]{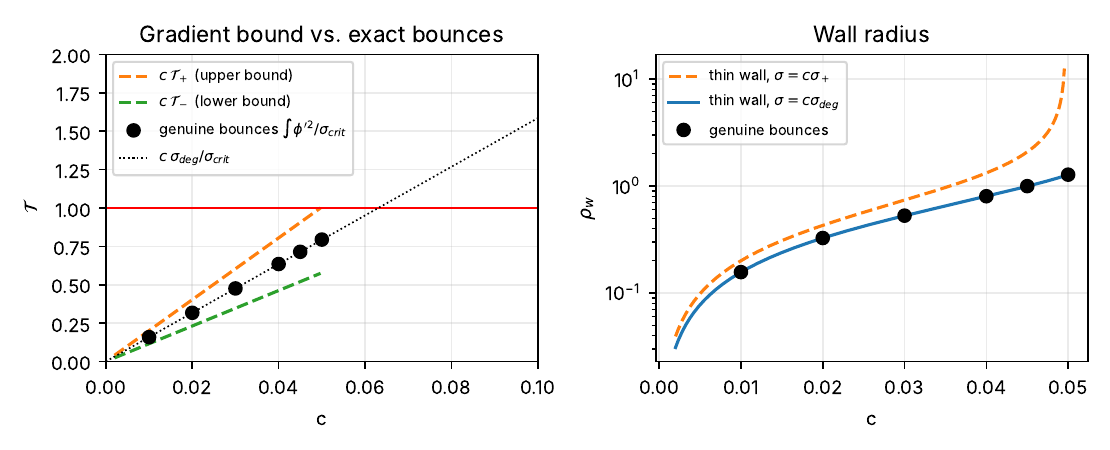}
%\optfig{fig3_threshold.pdf}{0.97}
\caption{Comparison of the numerical bounces with the gradient bounds and
TW estimates. Left: the numerical wall integral $\T_{\rm wall}$
(points), the rigorous bounds $c\,\T_-$ and $c\,\T_+$ (dashed), and the
auxiliary estimate $c\,\sigdeg/\sigcrit$ (dotted); the horizontal line marks
$\T=1$. Right: the numerical wall radius and the TW predictions
obtained using $\sigma_+$ (dashed) and $\sigdeg$ (solid).}
\label{fig:threshold}
\end{figure}

Figure~\ref{fig:bounce} shows a representative bounce at $c=0.05$. Figure~\ref{fig:threshold} compares the numerical wall integrals and radii with the rigorous bounds and the TW estimates; the horizontal line $\T=1$ is the TW critical value, not a numerically established bifurcation point of the full boundary-value problem.

%=====================================================================
\section{Constant-field configurations and the renormalised action} \label{sec:HM}

The non-existence theorem of Section~\ref{sec:proof} excludes nontrivial $O(4)$-symmetric bounces. One might ask whether a \emph{trivial} configuration -- a constant field at a stationary point -- could serve as a decay channel. This section addresses three questions: (i) what is the renormalised Euclidean action of such configurations, (ii) is the HM configuration admissible as a decay saddle in AdS and (iii) are there scalar instabilities at the barrier top that could mediate
decay?

\subsection{Renormalised action of \texorpdfstring{$H^4$}{H4}}

The Euclidean section of pure AdS$_4$ is the 4D hyperbolic space $H^4$. A constant configuration $\phi\equiv\phi_*$ at any stationary point is an exact solution, with $\rho=L_*\sinh(\xi/L_*)$ and $L_*^2=-3/V(\phi_*)$. From \eqref{eq:AdScutoff} and the counterterms (with $\Ren[h]$ the Ricci scalar of the induced boundary metric),
\begin{equation}
S_{\rm ct}=\oint\sqrt{h}\Big[\frac2L+\frac{L}{2}\Ren[h]\Big]
=4\pi^2L^2\Big[\sinh^3x_c+\tfrac32\sinh x_c\Big],
\label{eq:Sct}
\end{equation}
all divergences cancel (Appendix~\ref{Appendix.C}), leaving
\begin{equation}
S_{\rm ren}[H^4(L)]=4\pi^2L^2=\frac{12\pi^2}{|V|}.
\label{eq:Sren}
\end{equation}
This result was also checked by direct evaluation of the covariant action, including the bulk, Gibbons--Hawking and counterterm contributions, at a large radial cutoff. Two checks support \eqref{eq:Sren}: the coefficient is exactly half the dS value $-24\pi^2/V$, consistent with $\chi(H^4)=1$ versus $\chi(S^4)=2$; and \eqref{eq:Sren} agrees with the holographic sphere free energy $F_{S^3}=\pi L^2/(2G_4)$, where $G_4\equiv G$, obtained from the
renormalised gravitational action in the holographic framework \cite{Skenderis2002,JKPS2011}. Values: $F_{S^3}(\pht)=37.17281$, $F_{S^3}(\phf)=38.19624$, $F_{S^3}(\phtop)=39.81464$ and
\begin{equation}
B_{\rm HM}^{\rm formal}=4\pi^2(L_{\rm top}^2-L_f^2)=+1.61840208.
\label{eq:BHMformal}
\end{equation}
This is a formal difference between the renormalised actions of two distinct constant-field AdS solutions; it should not be confused with the action difference of an admissible decay saddle. In AdS, the coefficient is $12\pi^2$ and the sign is positive: no enhancement and no $\Gamma>1$ arises.\footnote{The frequently quoted $24\pi^2(1/|V_{\rm top}|-1/|V_f|)$ is the dS expression; it evaluates to
$+3.23680416$, and reversing the order gives $-3.23680416$, so quoting both signs is inconsistent.} A raw bulk integral on a fixed background -- without the GH term and counterterms -- is not the renormalised action and does not yield \eqref{eq:Sren}.

\subsection{Admissibility}

The decay path integral at fixed boundary data is over configurations with $\phi\to\phf$ at the conformal boundary. The constant configuration $\phi\equiv\phtop$ has $\phi|_\partial=\phtop\ne\phf$ and a different asymptotic AdS radius: it does not lie in that configuration space, whatever its action. The distinction is summarised below:

\begin{center}
\begin{tabular}{llll}
\toprule
Configuration & Euclidean section & boundary & HM admissible\\
\midrule
dS & compact $S^4$ & $\varnothing$ & yes\\
False-vacuum AdS & noncompact $H^4(L_f)$ & $S^3$ & yes\\
Barrier-top AdS & noncompact $H^4(L_{\rm top})$ & $S^3$ & \textbf{no}\\
\bottomrule
\end{tabular}
\end{center}

The obstruction is not the noncompactness of $H^4$: both constant AdS configurations are noncompact. Rather, it is the incompatibility of the barrier-top boundary value with the prescribed false-vacuum boundary condition. Lemma~\ref{lem:energy} shows that noncompactness is forced ($\rho\ge\xi$). Holographically, $F_{S^3}\propto L^2/G_4$ counts degrees of freedom; changing $L$ at fixed $\kappa$ changes the theory rather than the state within one theory \cite{Barbon2010}. This observation is consistent with the boundary-condition argument above; it should not be taken as a general claim that every pair of extrema of a bulk potential necessarily defines two distinct boundary theories. Two further corrections follow: $T=1/(2\pi L)$ is the dS GH temperature, and AdS has no
cosmological horizon and no periodic Euclidean time in this slicing, so no temperature is defined here. This subsection is an interpretive statement about the ensemble, not a theorem of the type of Theorem~\ref{thm:nonexist}.

\subsection{Scalar fluctuations at the barrier top}

Although the constant barrier-top configuration is not an admissible decay saddle, its scalar fluctuation operator can be studied independently on the fixed $H^4(L_{\rm top})$ background. With $m_{\rm top}^2=V''(\phtop)=-1.97517364153$ and $m_{\rm top}^2L_{\rm top}^2=-1.99199559967>-9/4$, the barrier top lies above the BF bound \cite{BF1982}; the dimensions are $\Delta_+=2.00794134$, $\Delta_-=0.99205866$. For square-integrable scalar fluctuations on $H^4$, the spectrum of $-\nabla^2$ begins at $9/(4L^2)$
\cite{McKean1970}, so the lower edge of $\mathcal{O}_\phi=-\nabla^2+m_{\rm top}^2$ is
\begin{equation}
\lambda_{\rm edge}=\frac{9}{4L_{\rm top}^2}+m_{\rm top}^2=0.25582561>0.
\label{eq:lambda-edge}
\end{equation}
Within this prescription, there is no negative scalar mode below the continuum threshold. Since $m_{\rm top}^2L_{\rm top}^2$ lies in the window $[-9/4,-5/4]$ where two dual descriptions exist, the spectral statement refers to the square-integrable operator domain used above; it does not by itself establish the corresponding spectrum for a different choice of boundary conditions. At $\phf$, $m^2L^2=3.485$ is far above this alternative-quantisation window.

This is \emph{not} a complete gravitational stability analysis: metric fluctuations, gauge fixing and gravitational boundary conditions have not been studied, and it does not make the constant solution a decay saddle. In particular, the transverse-traceless sector on a hyperbolic background requires a separate gauge-fixed analysis: the scalar gap $9/(4L^2)$ cannot simply be added to a mass-like term of the form $2/L^2$, and no transverse-traceless spectrum is claimed here. The positivity of the scalar spectrum in this
prescription neither establishes the existence of a decay saddle nor replaces the non-existence theorem for the false-vacuum boundary-value problem.

\subsection{What does exist}

The absence of a regular $O(4)$-symmetric bounce does not, by itself, exclude every possible inhomogeneous configuration connecting the two AdS extrema. The ordering $F_t<F_f<F_{\rm top}$ is compatible with a holographic flow from $\phf$ toward $\pht$, realised by a \emph{planar} domain-wall in the Fefferman--Graham radial direction, requiring a change of boundary source or vev; its action is infinite and it is not a bounce. However, this ordering alone does not prove the existence of a regular planar domain-wall solution; establishing such a solution requires a separate analysis of the planar field equations and their boundary conditions. The condition $\sigma>\sigcrit$ forbids closed walls, not planar ones. Accordingly, the non-existence result of this paper is a statement about regular, $O(4)$-symmetric CdL bounces with the standard false-vacuum AdS boundary condition; it does not constitute a general exclusion of all possible domain-walls, holographic flows or other nonperturbative configurations; see \cite{CveticSoleng1997}, \cite{Freedman2004} and \cite{Barbon2010}, \cite{Maldacena2010}.

%=====================================================================
\section{Superpotential: local structure and numerical continuation} \label{sec:super}

A global superpotential $W(\phi)$, if it exists, provides a first-order reformulation of the domain-wall equations and can serve as a diagnostic for the existence of BPS-like interpolating configurations. In AdS/CFT, the asymptotics of $W$ also encode the boundary behaviour of the dual field theory. This section examines whether a real, globally-defined superpotential exists for the reference potential and what its structure implies for the interpolation between the two AdS vacua. The analysis is complementary to the non-existence theorem: it does not enter the proof of Theorem~\ref{thm:nonexist}, but it provides independent evidence that no first-order (BPS) channel connects the two vacua.

In the normalisation
\begin{equation}
V=2\,[W'(\phi)]^2-3\,W(\phi)^2,
\label{eq:Wnorm}
\end{equation}
an AdS extremum has $W=1/L=H$, and
\begin{equation}
W'(\phi)=\pm\sqrt{\frac{V(\phi)+3W(\phi)^2}{2}}
\label{eq:Wfirstorder}
\end{equation}
requires $V+3W^2\ge0$. Expanding $W=W_f+\tfrac12w_2\,\delta\phi^2$ around $\phf$ with $W_f=H_f$ gives (symbolic check)
\begin{equation}
4w_2^2-6W_fw_2-m_f^2=0,\qquad w_{2,\pm}=\frac{\Delta_\pm}{2L_f}:\quad
w_{2,+}=1.97983408098,\quad w_{2,-}=-0.45486579041.
\end{equation}
(Had one expanded as $W_f+w_2\delta\phi^2$ the equation would instead read $16w_2^2-12W_fw_2-m_f^2=0$). The positive root is compatible with the standard fast-falloff dimension. The $\Delta_\pm$ here are the dimensionless dimensions of \eqref{eq:deltas}; writing $w_{2,\pm}=\Delta_\pm/2$ would be dimensionally inconsistent.

\subsection{Numerical continuation}

Both local branches were continued with adaptive DOP853 ($\mathrm{rtol}=10^{-12}$, $\mathrm{atol}=10^{-14}$, $\delta=10^{-5}$).
\begin{itemize}
\item On the $+\sqrt{\ }$(the positive-square-root) branch, both initial curvatures follow the same trajectory: it passes the barrier top with $W(\phtop)=1.26963064$, reaches $W(\pht)=2.33142629$ and continues to $\phi=12$ with $W=2.1124\times10^6$. Continued in the $-\sqrt{\ }$ (negative-square-root) branch, it reaches $\phi=-12$ with $W=1.3971\times10^6$. Along $[-12,12]$, the radicand stays strictly positive (global minimum $3.92\times10^{-10}$, attained next to the starting point; $>4\times10^{-6}$ away from it) and $W^2>-V/3$ everywhere. \item On the $-\sqrt{\ }$ branch, the flow terminates within $6\times10^{-6}$ of $\phtop$ with $W=0.99576866=1/L_{\rm top}$. This is structural: $(\phtop,H_{\rm top})$ is a fixed point of the first-order flow, since $V_{\rm top}+3H_{\rm top}^2=0$.
\end{itemize}
Since $W(\pht)=2.33142629\ne H_t=1.03054554$, this branch has no critical point at $\pht$; no BPS wall interpolates between the two vacua on it.

\begin{remark}[Relation between normalisations]
In the alternative normalisation $V=\tfrac12W_\phi^2-\tfrac34W^2$, one has $W\to2W$, giving $W(\phf)=2.03329105$, $W(-0.20)=2.07888781$,
$W(\phtop)=2.53926128$ and $W(\pht)=4.66285259$, against $2H_t=2.06109108$. Values quoted in either normalisation are consistent once the factor of two in $W$ and the branch direction are specified.
\end{remark}

\subsection{Large-field behaviour}\label{sec:largefield}

For $|\phi|\to\infty$, $V\sim\tfrac32\phi^4$ and \eqref{eq:Wnorm} gives $(W')^2=\tfrac12V+\tfrac32W^2$. A polynomial ansatz $W\sim c|\phi|^n$ admits no dominant balance (the $W^2$ term always dominates $W'^2$ and $W^2\ll V$ is inconsistent with it). In the regime $W^2\gg V$, dividing by $W^2$,
\begin{equation}
\frac{W'}{W}=\pm\sqrt{\frac32}
\Big[1+\frac{V}{6W^2}+O\Big(\frac{V^2}{W^4}\Big)\Big],\qquad
W\sim C\,e^{\pm\sqrt{3/2}\,\phi}.
\label{eq:Wlarge}
\end{equation}
This regime is realised by the numerical continuation: $W'/W=1.224928,\,1.224746,\,1.224745$ at $\phi=6,9,12$ against
$\sqrt{3/2}=1.224745$, with $V/(6W^2)=1.5\times10^{-4},\,5.2\times10^{-7},\, 1.1\times10^{-9}$; and $|W'|/W=1.225296,\,1.224747,\,1.224745$ at $\phi=-6,-9,-12$. The exponential growth is the natural counterpart of the quartic potential; it does not by itself establish a positive-energy theorem.

\subsection{Limitations}

A flat-wall superpotential does not solve the spherical problem: for $O(4)$, the Hamilton--Jacobi function depends on $\rho$ and $\phi$ and a separated ansatz leaves a curvature contribution proportional to $3/\rho^2$. A single-variable $W(\phi)$ cannot solve the full spherical problem for all $\rho$. Global existence of a real branch on the tested domain is necessary but not sufficient
for a positive-energy theorem: the asymptotics of $W$ and the boundary conditions of the theorem must still be verified
\cite{Witten1981}, \cite{Boucher1984}, \cite{Townsend1984}, \cite{GHW1983}, \cite{Freedman2004}, \cite{HertogHorowitz2005}, \cite{Amsel2007}. We do not claim such a theorem; the superpotential analysis is a complementary diagnostic and does not enter Theorem~\ref{thm:nonexist}.

For a planar BPS wall, the first-order flow relates the wall tension to the difference of the superpotential at its endpoints \cite{CveticSoleng1997}, \cite{Freedman2004}. In the normalisation where $W=2H/\kappa$ at AdS extrema, the corresponding endpoint difference has magnitude $2|H_t-H_f|/\kappa$, numerically coinciding with the TW critical tension. This coincidence is a relation between the two bounds; it does not establish the existence of a BPS interpolating solution for the reference potential. Such existence would require a global first-order solution with the appropriate critical points at both vacua. This correspondence is normalisation-dependent and is quoted only as a structural remark.

\subsection{Summary}

The superpotential analysis supports, but does not replace, the non-existence theorem. Three conclusions follow: (i)~a real, globally-defined superpotential exists on the tested domain $[-12,12]$, with exponential growth at large $|\phi|$; (ii)~the branch with the negative sign in equation \eqref{eq:Wfirstorder} terminates at the barrier top, which is a fixed point of the first-order flow and does not reach the true vacuum; (iii)~since $W(\pht)\ne H_t$, no BPS wall interpolates between the two AdS vacua. The absence of a BPS channel is consistent with the absence of a regular $O(4)$ bounce, but the two statements are logically independent: the theorem excludes all regular solutions, not merely first-order ones.

%=====================================================================
\section{Off-shell trial profiles} \label{sec:trial}

\begin{figure}[ht]
\centering
%\optfig{fig1_potential_trajectories.pdf}{0.97}
\includegraphics[width=0.97\linewidth]{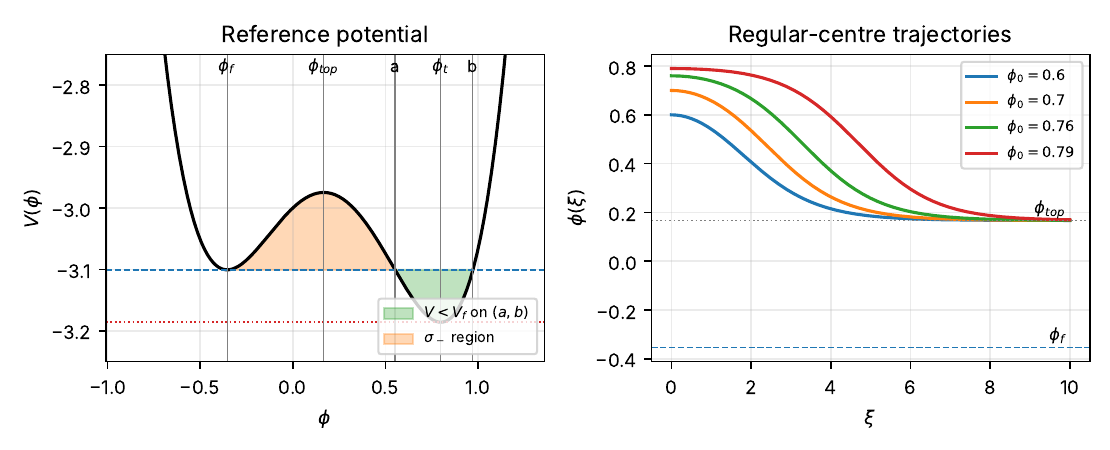}
\caption{Left: the reference potential. The region $V<V_f$ is $(a,b)$ and the shaded field range $[\phf,a]$ is the interval entering the lower-bound integral $\sigma_-$. Right: representative regular-centre trajectories of \eqref{eq:scalar}--\eqref{eq:rho} from the scans of Section~\ref{sec:numerics}, for several central values $\phi_0$; over the displayed range, they approach the barrier value $\phtop$ rather than the false-vacuum value $\phf$. These finite-domain trajectories are illustrative and are not, by themselves, a proof of the non-existence theorem.}
\label{fig:potential}
\end{figure}

To illustrate the severity of the exact bounds and to rule out simple analytic ansatz, we examine two trial profiles that interpolate between the two vacua in a plausible-looking way. Both are off-shell diagnostics: neither satisfies the full set of field equations and regularity conditions, neither is a bounce and neither associated action is a decay exponent. They should be contrasted with the genuine bounces of Section~\ref{sec:bounces}, which satisfy the tested acceptance criteria (Table~\ref{tab:accept}). Figure~\ref{fig:potential} shows the reference potential together with the regular-centre trajectories of Section~\ref{sec:numerics}; the trial profiles below are a different, prescribed diagnostic, not solutions obtained by integrating the field equations.

\subsection{Asymmetric profile on a fixed background}

The first profile is
\begin{equation}
\phi_{\rm tr}(\xi)=\phf+\frac{\phi_{\rm amp}-\phf}{2}
\Big[1-\tanh\!\Big(\frac{\xi-\xi_w}{\Delta}\Big)\Big],
\end{equation}
with $\phi_{\rm amp}=0.4815$, $\xi_w=0.8575$, $\Delta=0.7112$, evaluated on a fixed false-vacuum AdS background $\rho=L_f\sinh(\xi/L_f)$. Here $\phi_{\rm amp}$ is an amplitude parameter of the ansatz, not the central value $\phi_{\rm tr}(0)$ and not the bounce parameter $\phi_0$ of the preceding sections. Computed values give
\begin{equation}
\phi_{\rm tr}'(0)=-0.17741509\ne0,\qquad
\max_{[0.05,\,8]}\bigl|\mathcal{R}_\phi\bigr|=11.9938,
\end{equation}
where $\mathcal{R}_\phi=\phi''+3(\rho'/\rho)\phi'-V'(\phi)$ is the residual of \eqref{eq:scalar} on the fixed background. The interval $[0.05,8]$ avoids the coordinate pole at $\xi\to0$ and the far region where the profile is exponentially close to $\phf$. The regularity condition $\phi'(0)=0$ is violated and the residual is of order ten: this ansatz is far from a solution.

\subsection{Symmetric profile and the gradient budget}

The second profile is centred on the midpoint of the two vacua,
\begin{equation}
\phi_{\rm tr}(\xi)=\frac{\pht+\phf}{2}
-\frac{\Delta\phi}{2}\tanh\!\Big(\frac{\xi-\xi_w}{\ell}\Big),
\end{equation}
with $\Delta\phi=\pht-\phf=1.15290746$, $\ell=\delta_w=0.71153679$ \eqref{eq:wall-thickness} and $\xi_w=1.40$; the midpoint value is $\phi_m=(\pht+\phf)/2=0.22269322$. For this diagnostic, we prescribe a piecewise-AdS geometry, with the true-vacuum geometry inside the matching radius and the false-vacuum geometry outside,
\begin{equation}
\rho_{\rm tr}(\xi)=
\begin{cases}
L_t\sinh(\xi/L_t), & 0\le\xi\le\xi_w,\\[1mm]
L_f\sinh\big((\xi-\xi_s)/L_f\big), & \xi\ge\xi_w,
\end{cases}
\end{equation}
where $\xi_s=-0.00721280$ is fixed by continuity at $\xi_w$, i.e.\ $L_t\sinh(\xi_w/L_t)=L_f\sinh((\xi_w-\xi_s)/L_f)$. This construction has a regular centre, $\rho_{\rm tr}(0)=0$ and $\rho_{\rm tr}'(0)=1$, but continuity of the radius alone does not impose the gravitational junction conditions and does not make the scalar profile a solution of the coupled equations.

With $u_0=-\xi_w/\ell=-1.96757219$, the integrated gradient follows in closed form from $\int_{u_0}^\infty\sech^4u\,\dd u$:
\begin{equation}
I_{\rm tr}\equiv\int_0^\infty\phi_{\rm tr}'^2\dd\xi
=\frac{(\Delta\phi)^2}{4\ell}
\Big[\tfrac23-\tanh u_0+\tfrac13\tanh^3u_0\Big]=0.62201010,
\end{equation}
confirmed independently by adaptive quadrature to all displayed digits. \footnote{Note that $I_{\rm tr}$, not $\tfrac12I_{\rm tr}=0.31100505$, is the quantity bounded by Theorem~\ref{thm:twosided}; confusing the two understates the discrepancy by
a factor of two.} The dimensionless diagnostic ratio is
\begin{equation}
\T_{\rm tr}=\frac{I_{\rm tr}}{\sigcrit}=22.37444\gg1.
\end{equation}
This comparison is a diagnostic of the chosen ansatz, not an application of Theorem~\ref{thm:twosided} to an arbitrary off-shell function: the theorem constrains regular solutions of the coupled equations and the present profile is not one. What the number shows is that this interpolation is incompatible with the gradient budget available to any regular bounce.

At the matching radius $\rho_w=L_t\sinh(\xi_w/L_t)=1.93882896$, with $c_t=\sqrt{1+H_t^2\rho_w^2}=2.23432539$ and $c_f=\sqrt{1+H_f^2\rho_w^2}=2.21025842$, inserting $\sigma\to I_{\rm tr}$ in the TW expression \eqref{eq:Bthin} gives the formal value $B_{\rm tr}=86.25646$. Neither the stationarity of the radius nor the junction conditions underlying \eqref{eq:Bthin} have been imposed on these data, and $I_{\rm tr}$ is not established as a physical wall tension, so $B_{\rm tr}$ is
only the TW expression evaluated on trial data. The scalar residual at the wall centre, using $V'(\phi_m)=-0.11106870$ and the mean $\bar f_w=1.14620317$ of the one-sided values $f_t(\xi_w)=c_t/\rho_w$ and $f_f(\xi_w)=c_f/\rho_w$, is
\begin{equation}
\mathcal{R}_\phi(\xi_w)=\phi_{\rm tr}''+3\bar f_w\phi_{\rm tr}'-V'(\phi)
\big|_{\xi_w}=-2.67473,
\end{equation}
of the same order as the individual terms in the scalar equation rather than a small numerical error. The profile therefore fails both the equation of motion and the gradient budget required of a regular bounce.

Two cautions follow. The finite value $B_{\rm tr}$ must not be read as a bounce action or a decay exponent. And a large trial action is not evidence of non-existence: a genuine bounce may have $B\gg1$. The exclusion rests on Theorems~\ref{thm:twosided} and~\ref{thm:nonexist}, not on these trial profiles.

%=====================================================================
\section{Scope and outlook} \label{sec:scope}

The results of this paper concern one precisely specified boundary-value problem. We close by delimiting what has been established and identifying what remains open.

\subsection{Scope}

Theorem~\ref{thm:nonexist} excludes a single semiclassical saddle: a nontrivial, regular, single-field, $O(4)$-symmetric CdL bounce satisfying the false-vacuum boundary condition (H2) in asymptotically AdS$_4$, under the structural assumptions of Section~\ref{sec:lemmas}. Configurations outside this boundary-value problem are not excluded. These include saddles without $O(4)$ symmetry; multi-field decay processes, whose path in field space need not traverse the region constrained by Theorem~\ref{thm:twosided}; singular configurations, which lie outside the regularity hypothesis (H1); and decay seeded by pre-existing black holes
\cite{GregoryMossWithers2014,GMMM2018}. Nor does the theorem address alternative scalar boundary conditions, in which the second asymptotic mode of \eqref{eq:twomodes} is not set to zero, or other boundary ensembles such as the thermal ensemble with boundary geometry $S^1_\beta\times S^2$.

Because the specified saddle is absent, there is no bounce action, decay exponent or fluctuation prefactor to compute: with no solution in this class, there is no background about which to expand. The finite trial value $B_{\rm tr}=86.25646$ of Section~\ref{sec:trial} is not a substitute for any of these quantities. Conversely, the absence of this channel does not imply absolute stability of the false vacuum or that the total decay rate vanishes; other channels, not examined here, may still contribute.

\subsection{Outlook}

At least two directions would extend the present results.

\paragraph{Continuation to the threshold.}
Genuine bounces in the rescaled family $V_c(\phi)=V(\phi/c)$ were constructed only up to $c=0.05$ ($\T_{\rm wall}\simeq0.79$). Verifying the $(1-\T)^{-1/2}$ scaling of \eqref{eq:thresholdasym} on exact solutions requires approaching the estimated threshold $c_{\rm th}\simeq0.0631$. Collocation did not converge at $c=0.055$ and $c=0.06$, consistent with exponential ill-conditioning of the linearised problem, $\sim e^{\sqrt{V''(\pht)}\,\xi_w/c}$ (Section~\ref{sec:bounces}); this explanation has not been verified independently. The scaling exponent is therefore \emph{not} established on exact bounce solutions here. A better-conditioned formulation -- a compactified radial coordinate or pseudo-arclength continuation in $c$ -- would be needed.

\paragraph{Global superpotential and other channels.}
A controlled global superpotential analysis would clarify whether the hypotheses of a positive-energy theorem hold at fixed boundary data. This requires not only a real branch, but its global and asymptotic behaviour and compatibility with the relevant boundary conditions; the finite-range continuation of Section~\ref{sec:super} does not establish these requirements. Separately, the planar domain-wall sector noted in Section~\ref{sec:HM} and the non-$O(4)$ channels listed above remain open and would require their own existence analysis.

%=====================================================================
\section{Conclusions} \label{sec:conclusions}

We have derived a potential-dependent lower bound on the integrated scalar gradient for regular $O(4)$-symmetric CdL bounces between two AdS$_4$ vacua. Combining it with the general geometric upper bound yields an exact two-sided constraint without invoking the TW approximation (Theorem~\ref{thm:twosided} and Corollary~\ref{cor:criterion}). Within the TW junction description, the corresponding wall-tension condition is necessary and sufficient for a finite-radius stationary junction solution, whose radius and Euclidean action diverge as $(1-\T)^{-1/2}$ when the critical tension is approached from below.

For the explicit quartic model of Section~\ref{sec:model}, two quantitatively different contradictions exclude the stated boundary-value problem (Theorem~\ref{thm:nonexist}): the dissipation requirement exceeds the available energy by $0.10362$, certified by outward-rounded interval arithmetic, and the required scalar gradient exceeds the geometric ceiling by a factor $\T_-\simeq11.56$. Both arguments follow from the exact field-equation identities and the structural lemmas established here. Strict monotonicity of the scalar profile is proved for the potential class considered and is used to establish the supplementary potential-dependent upper bound $\sigma_+$; neither of the two exclusion arguments requires strict monotonicity.

Genuine bounces constructed numerically for $V(\phi/c)$ with $c\le0.05$ (Section~\ref{sec:bounces}) satisfy the lemmas, the exact identities and both bounds and reproduce the TW wall radius to $0.13\%$ and the action to $0.6\%$, so the machinery is not vacuous. They also show that the potential-only criterion is sufficient for exclusion but not sharp, with a slack of about $1.37$ in that family.

The remaining diagnostics are consistent with the non-existence conclusion but are not its basis: shooting, constraint monitoring, the global identities, a turning-point audit, collocation and two neighbouring-potential audits ($45$ and $180$ models, all excluded). The barrier top is BF stable at the scalar level, the HM configuration is inadmissible at fixed conformal-boundary data and has a positive renormalised action difference, and a single-variable superpotential does not solve the spherical problem.

Within this scope, the specified regular single-field $O(4)$ CdL problem has no nontrivial solution. We make no claim of priority for the broad phenomenon of AdS non-existence. The result does not establish absolute vacuum stability, does not exclude other channels and does not determine the total decay rate; the open directions are listed in Section~\ref{sec:scope}. More broadly, the CdL/HM competition familiar from dS space does not carry over to AdS, and near-degeneracy of AdS vacua obstructs rather than facilitates tunnelling.

\section*{Declaration of the Use of AI Tools}

Generative AI tools including ChatGPT (GPT-6), Claude (Sonnet 5.5) and Qwen (4-Max) were used to assist in writing the manuscript and in checking analytical and numerical calculations. All calculations and results are verified by the author.

%\section*{Acknowledgments}
%?????[To be completed.]?????

%=====================================================================
\begin{appendices}

%=====================================================================
\section{\large{Constraint preservation and central expansion}} \label{Appendix.A}

This appendix verifies two technical facts used in the main text: the preservation of the Einstein constraint by the evolution equations and the regular-centre coefficients that initialise the integrations of Section~\ref{sec:numerics}.

With $\mathcal{C}$ as in \eqref{eq:numerical-constraint}, \eqref{eq:constraint} reads $\mathcal{C}=0$. Using \eqref{eq:rho} in the form $2\rho'\rho''=-\frac23\rho\rho'(\phi'^2+V)$ and \eqref{eq:scalar} in the form $\phi'\phi''-V'\phi'=\phi'(V'-3f\phi')-V'\phi'=-3f\phi'^2$, together with $\rho^2f=\rho\rho'$, we obtain
\begin{align}
\mathcal{C}'&=2\rho'\rho''-\frac13\Big[2\rho\rho'
\big(\tfrac12\phi'^2-V\big)+\rho^2(\phi'\phi''-V'\phi')\Big]\notag\\
&=-\frac23\rho\rho'(\phi'^2+V)+\frac23\rho\rho'(\phi'^2+V)=0,
\end{align}
where in the second line, the square bracket $2\rho\rho'(\tfrac12\phi'^2-V)-3\rho\rho'\phi'^2$ has been reduced to $-2\rho\rho'(\phi'^2+V)$. The two terms cancel identically, the $V$-proportional and $\phi'^2$-proportional parts each vanishing separately. At the regular centre, $\rho(0)=0$ and $\rho'(0)=1$, hence $\mathcal{C}(0)=0$; combined with $\mathcal{C}'\equiv0$, this gives $\mathcal{C}(\xi)=0$ for all $\xi\ge0$. Thus \eqref{eq:scalar} and \eqref{eq:rho} together with (H1) imply \eqref{eq:constraint} at every finite radius, as announced in Section~\ref{sec:setup}. This is the explicit counterpart of the preservation of the Hamiltonian constraint guaranteed by diffeomorphism invariance.

Two consequences should be kept distinct. Because $\mathcal{C}$ is conserved on the exact flow, a defect introduced by discretisation does not decay: it is carried to the endpoint. Separately, because the scalar-energy contribution to $\mathcal{C}$ carries the prefactor $\rho^2$, an error $\delta E$ in $E=\tfrac12\phi'^2-V$ produces a raw residual $|\delta\mathcal{C}|=\tfrac13\rho^2|\delta E|$, which grows like $e^{2\xi/L}$ in AdS. Together, these are why the normalised diagnostic $\mathcal{C}_{\rm norm}$ of Section~\ref{sec:numerics} is monitored throughout the integration rather than checked only at the endpoint.

The two exact identities follow by differentiating \eqref{eq:Ef} and using
\eqref{eq:scalar}, \eqref{eq:rho} and \eqref{eq:constraint-f}:
\begin{align}
E'&=\phi'\phi''-V'\phi'=-3f\phi'^2,\notag\\
f'&=\frac{\rho''}{\rho}-f^2
=-\frac13(\phi'^2+V)-\frac{1}{\rho^2}-\frac13\big(\tfrac12\phi'^2-V\big)\notag\\
&=-\frac{1}{\rho^2}-\frac12\phi'^2,\notag
\end{align}
which are \eqref{eq:Eprime} and \eqref{eq:fprime} respectively.

For the central expansion, (H1) fixes $\phi$ to be even and $\rho$ odd in $\xi$, reflecting the $O(4)$ symmetry about the centre. Substituting $\phi=\phi_0+a_2\xi^2+a_4\xi^4+\dots$ and $\rho=\xi+b_3\xi^3+b_5\xi^5+\dots$ into \eqref{eq:scalar} and \eqref{eq:rho} and matching powers of $\xi$ gives
\begin{align}
8a_2&=V', & 24a_4+12a_2b_3&=V''a_2,\notag\\
6b_3&=-\tfrac13V, & 20b_5&=-\tfrac13\big(4a_2^2+V'a_2+b_3V\big),\notag
\end{align}
whence
\begin{equation}
a_2=\frac{V'}{8},\qquad a_4=\frac{V'}{192}\Big(V''+\frac23V\Big),
\end{equation}
\begin{equation}
b_3=-\frac{V}{18},\qquad b_5=\frac{V^2}{1080}-\frac{V'^2}{320},
\end{equation}
where $V$, $V'$ and $V''$ are evaluated at $\phi_0$; the leading coefficients reproduce \eqref{eq:expansion}. These are the coefficients used to start the integrations at $\xi=10^{-3}$ and to fix the centre conditions in the collocation tests (Section~\ref{sec:numerics}, Appendix~\ref{Appendix.F}). As a check, for a constant scalar at an AdS extremum, $V'=0$ and $V=-3/L^2$, one has $a_2=a_4=0$, so $\phi$ is constant, while $b_3=1/(6L^2)$ and $b_5=1/(120L^4)$ reproduce $\rho=L\sinh(\xi/L)=\xi+\xi^3/(6L^2)+\xi^5/(120L^4)+O(\xi^7)$. The cancellations above and all four coefficients were also verified symbolically (Appendix~\ref{Appendix.G}).

%=====================================================================
\section{\large{Reference-model numerical values and elementary
evaluation of the tensions}} \label{Appendix.B}

This appendix collects, for reproducibility, the full-precision numerical values of the reference model (B.1), the exact potential factorisations used in the proofs (B.2), and the elementary closed-form evaluation of the tension integrals $\sigma_\pm$ together with the quadrature accuracy they require (B.3--B.4). It introduces no new physical input beyond Section~\ref{sec:model}.

\subsection*{B.1\quad Full-precision numerical values}

For reproducibility, the full-precision values of the reference model \eqref{eq:potential-general} with parameters \eqref{eq:model-parameters} are collected here. The first and second derivatives are
\begin{equation}
V'(\phi)=-\frac54\phi-\frac{9}{\sqrt6}\phi^2+6\phi^3-F,\qquad
V''(\phi)=18\phi^2-\frac{18}{\sqrt6}\phi-\frac54.
\end{equation}
The stationary points of $V$, isolated by interval bisection on $V'$ with outward-rounded arithmetic (Appendix~\ref{Appendix.E}), are:
\begin{align}
\phf&=-0.35376050913999834, & V_f&=-3.10070438297149049,\\
\phtop&=0.16698599588451797, & V_{\rm top}&=-2.97466566974029951,\\
\pht&=0.79914694895127489, & V_t&=-3.18607233508351765,
\end{align}
with second derivatives
\begin{equation}
V''(\phf)=3.60223517651,\quad V''(\phtop)=-1.97517364153,\quad
V''(\pht)=4.37293846503.
\end{equation}
Thus $\phf$ and $\pht$ are local minima and $\phtop$ the intervening local maximum. The energy scales are
\begin{equation}
\varepsilon=V_f-V_t=0.08536795211202717,\qquad
\Delta V=V_{\rm top}-V_f=0.12603871323119097,
\end{equation}
with $\Delta V>\varepsilon$. Since all three stationary values are negative, all three extrema are AdS. The AdS radii and inverse radii are
\begin{equation}
L_f=0.983627010004,\quad L_{\rm top}=1.004249320820,\quad
L_t=0.970359834082,
\end{equation}
\begin{equation}
H_f=1.01664552704330702,\quad H_t=1.03054554081540030,\quad
H_{\rm top}=0.99576866,
\end{equation}
and
\begin{equation}
\bar H=\tfrac12(H_f+H_t)=1.02359553393,\qquad
\bar L=1/\bar H=0.97694838.
\end{equation}
The false-vacuum fluctuation gives $m_f^2L_f^2=3.48524212397$ and, from $\Delta(\Delta-3)=m_f^2L_f^2$ \eqref{eq:deltas},
\begin{equation}
\Delta_+=3.89483655475,\qquad \Delta_-=-0.89483655475.
\end{equation}
The corresponding barrier-top fluctuation quantities are given in Section~\ref{sec:HM}.

\subsection*{B.2\quad Exact factorisations}

The factorisation \eqref{eq:factor} has full-precision roots
\begin{equation}
a=\phstar=0.55178013481408677,\qquad
b=0.97223746439363594,
\label{eq:ab-full}
\end{equation}
verified by polynomial division and by high-precision numerical checks (Appendix~\ref{Appendix.G}). The sum of roots gives
\begin{equation}
2\phf+a+b=0.81649658092772603=\frac{2}{\sqrt6},
\end{equation}
matching the $\phi^3$ coefficient exactly. Hence $V<V_f$ exactly on $(a,b)$ and $V>V_f$ on $(-\infty,a)\setminus\{\phf\}$ and on $(b,\infty)$.

Similarly,
\begin{equation}
V(\phi)-V_t=\frac32(\phi-\pht)^2q_+(\phi),
\label{eq:qplus-def}
\end{equation}
with
\begin{equation}
q_+(\phi)=\phi^2+0.78179731697482376\,\phi+0.19423936843264809,
\label{eq:qplus-app}
\end{equation}
or, completing the square,
\begin{equation}
q_+(\phi)=(\phi+0.39089865848741188)^2+(0.20356229323081872)^2>0.
\end{equation}
The discriminant of $q_+$ is $-0.165750428902\ldots<0$, confirming $q_+>0$ for all $\phi\in\mathbb{R}$; the factorisation \eqref{eq:qplus-def} therefore also shows $V(\phi)\ge V_t$ for all real $\phi$, with equality only at $\phi=\pht$.

\subsection*{B.3\quad Closed-form evaluation of the tensions}

Each quartic $V-V_{\rm vac}$ has a double root at the corresponding vacuum. Using the completed square \eqref{eq:qplus-app} and defining
\begin{equation}
q_-\equiv(\phi-a)(\phi-b)
=(\phi-0.76200879960386)^2-(0.21022866478977)^2,
\end{equation}
the two tensions \eqref{eq:sigmas} become
\begin{equation}
\sigma_-=\sqrt3\int_{\phf}^{a}(\phi-\phf)\sqrt{q_-}\,\dd\phi,
\qquad
\sigma_+=\sqrt3\int_{\phf}^{\pht}(\pht-\phi)\sqrt{q_+}\,\dd\phi,
\end{equation}
where $\phi-\phf\ge0$ and $\pht-\phi\ge0$ on the respective ranges. Both reduce to the elementary integral
\begin{equation}
\begin{split}
\int(A-u)\sqrt{u^2\pm c^2}\,\dd u
={}&\frac{A}{2}\Big[u\sqrt{u^2\pm c^2}\\
&\quad\pm c^2\ln\big(u+\sqrt{u^2\pm c^2}\big)\Big]
-\frac13(u^2\pm c^2)^{3/2}.
\end{split}
\label{eq:elementary-integral}
\end{equation}
For $\sigma_+$, set $u=\phi+0.39089865848741188$, so that $q_+=u^2+c_+^2$ with $c_+=0.20356229323081872$ and $\pht-\phi=A-u$ with
$A=\pht+0.39089865848741188=1.19004560743869$; the limits are $u_f=\phf+0.39089865848741188=0.03713814934741$ and $u=A$. This is \eqref{eq:elementary-integral} with the upper sign.

For $\sigma_-$, set $w=0.76200879960386-\phi$, so that $\dd\phi=-\dd w$, $q_-=w^2-c_-^2$ with $c_-=0.21022866478977$, and $\phi-\phf=A-w$ with $A=0.76200879960386-\phf=1.11576930874386$. The limits become $w=1.11576930874386$ at $\phi=\phf$ and $w=c_-$ at $\phi=a$; reversing them to absorb the sign from $\dd\phi=-\dd w$ gives the lower-sign form of \eqref{eq:elementary-integral} on $[c_-,A]$. The antiderivative is finite at $w=c_-$ because the integrand vanishes there.

In both cases, the definite integral is $F(\text{upper})-F(\text{lower})$; quoting only the upper-limit value omits the (finite) lower-limit contribution and is a common source of error. Both closed forms agree with adaptive high-precision quadrature to $10^{-12}$ (Appendix~\ref{Appendix.G}).

\subsection*{B.4\quad Quadrature accuracy}

For $\sigma_+$, the integrand is nonzero at $\phf$ (where $V-V_t=\varepsilon>0$) and vanishes linearly at $\pht$ (double root); it is
smooth, so composite Simpson converges at fourth order. For $\sigma_-$, the integrand vanishes as $\sqrt{a-\phi}$ at the upper endpoint. This square-root behaviour is removable: with $\phi=a-t^2$, $0\le t\le\sqrt{a-\phf}$, the integral becomes
\begin{equation}
\sigma_-=2\sqrt3\int_0^{\sqrt{a-\phf}}
t^2(a-\phf-t^2)\sqrt{t^2+b-a}\,\dd t,
\label{eq:sigma-minus-regular}
\end{equation}
whose integrand is smooth at $t=0$. Adaptive high-precision quadrature of the regular form, independently checked against the elementary antiderivative
\eqref{eq:elementary-integral}, gives
\begin{equation}
\sigma_-=0.3212697798003286,\qquad
\sigma_+=0.5594678447151955,
\end{equation}
the values used in the main text; hence $\T_-=\sigma_-/\sigcrit=\sigma_-/2(H_t-H_f)\simeq11.5565\gg1$, so the exclusion does not depend on the last quoted digits.

\begin{status}[Quadrature accuracy]\label{st:simpson}
With $n=2\times10^5$ subintervals, direct composite Simpson gives $\sigma_+=0.559467844715198$ (fourteen digits, consistent with fourth
order), but $\sigma_-=0.321269779005$, correct to only nine digits, consistent with the $h^{3/2}$ order of a square-root endpoint. This is why the regularised form \eqref{eq:sigma-minus-regular}, an adaptive rule or truncation to nine digits must be used for $\sigma_-$; the non-existence conclusion is insensitive to these last digits.
\end{status}

%=====================================================================
\section{\large{Counterterms and scheme independence}} \label{Appendix.C}

This appendix makes explicit the divergence cancellation leading to \eqref{eq:Sren} and explains the sense in which the renormalised action, and the physical quantities derived from it, are independent of the finite counterterm scheme.

For a round $S^3$ of areal radius $\rho_c=L\sinh x_c$ (with $x_c=\xi_{\rm cut}/L$), the induced metric $h_{ab}$ has Ricci scalar
$\Ren[h]=6/\rho_c^2$ and $\oint\sqrt h=2\pi^2\rho_c^3$. The counterterm action \eqref{eq:Sct} of Section~\ref{sec:HM} is
\begin{equation}
S_{\rm ct}=\oint\sqrt{h}\Big[\frac2L+\frac{L}{2}\Ren[h]\Big].
\label{eq:Sct-app}
\end{equation}
Substituting the round-$S^3$ values,
\begin{equation}
S_{\rm ct}=2\pi^2\rho_c^3\Big[\frac2L+\frac{L}{2}\frac{6}{\rho_c^2}\Big]
=\frac{4\pi^2\rho_c^3}{L}+6\pi^2L\rho_c
=4\pi^2L^2\Big[\sinh^3x_c+\tfrac32\sinh x_c\Big].
\label{eq:Sct-round}
\end{equation}
Adding this to the unrenormalised action \eqref{eq:AdScutoff},
\begin{equation}
S_E+S_{\rm ct}
=4\pi^2L^2\Big[1-\cosh^3x_c+\sinh^3x_c+\tfrac32\sinh x_c\Big].
\label{eq:Ssum}
\end{equation}
Using $\cosh^3x-\sinh^3x=\tfrac34e^x+\tfrac14e^{-3x}$ and $\tfrac32\sinh x=\tfrac34(e^x-e^{-x})$, the divergent $e^{x_c}$ terms
cancel identically,
\[
-\cosh^3x_c+\sinh^3x_c+\tfrac32\sinh x_c
=-\tfrac14e^{-3x_c}-\tfrac34e^{-x_c},
\]
and hence
\begin{equation}
S_E+S_{\rm ct}=4\pi^2L^2\Big[1-\tfrac14e^{-3x_c}-\tfrac34e^{-x_c}\Big]
\;\xrightarrow{x_c\to\infty}\;4\pi^2L^2=\frac{12\pi^2}{|V|},
\label{eq:Sren-app}
\end{equation}
which is \eqref{eq:Sren}.

The renormalised action is nevertheless defined only up to finite local counterterms. In three boundary dimensions, the only additional finite, Weyl-invariant term is
\begin{equation}
S_{\rm Weyl}=c_{\rm fin}\oint\sqrt h\,\Ren[h]^{3/2},
\label{eq:SWeyl}
\end{equation}
with a fixed scheme-dependent coefficient $c_{\rm fin}$. For a round $S^3$, $\sqrt h\,\Ren[h]^{3/2}=\rho_c^3\sqrt{h_{S^3}}\cdot6^{3/2}/\rho_c^3=6^{3/2}\sqrt{h_{S^3}}$, with $h_{S^3}$ the metric of the unit round three-sphere, so
\begin{equation}
S_{\rm Weyl}=c_{\rm fin}\,2\pi^2\cdot6^{3/2},
\label{eq:SWeyl-round}
\end{equation}
independently of $\rho_c$ and $L$. This is therefore a state-independent constant: the same value is added to the renormalised action of every AdS vacuum. Consequently, it cancels in $B_{\rm HM}=S_{\rm ren}[H^4(L_{\rm top})]-S_{\rm ren}[H^4(L_f)]$ and in any free-energy difference between two AdS vacua compared in the same scheme and with the same boundary geometry. These physical quantities are thus scheme-independent even though the individual renormalised actions are not.

This scheme independence concerns differences of renormalised actions; it does not by itself establish that the two configurations belong to the same physical boundary-value problem. In particular, the HM configuration does not satisfy the false-vacuum boundary condition (Section~\ref{sec:HM}), so its formally computed renormalised action difference, although scheme-independent, is not a decay exponent for the false-vacuum problem studied here.

%=====================================================================
\section{\large{Threshold expansion of the action}} \label{Appendix.D}

This appendix derives the threshold asymptotics of the TW action, \eqref{eq:thresholdasym}, and shows explicitly why both divergent terms must be retained. Let $\rho$ denote the stationary bubble radius obtained from the TW junction condition \eqref{eq:junction}, and set
\[
c_i\equiv\sqrt{1+H_i^2\rho^2},\qquad i=f,t,
\]
as in \eqref{eq:junction}; this $c_i$ is the slope $\rho'$, not the family parameter of Section~\ref{sec:family}. For $\rho\gg L_i$,
\begin{equation}
c_i=\frac{\rho}{L_i}+\frac{L_i}{2\rho}+O(\rho^{-3}),
\qquad
L_i^2(c_i^3-1)=\rho^3H_i+\tfrac32L_i\rho-L_i^2+O(\rho^{-1}).
\label{eq:ci-expansion}
\end{equation}
Substituting into \eqref{eq:Bthin} and using $\sigcrit=2(H_t-H_f)$,
\begin{equation}
B_{\rm thin}=2\pi^2\rho^3(\sigma-\sigcrit)+6\pi^2\rho(L_f-L_t)
+4\pi^2(L_t^2-L_f^2)+O(\rho^{-1}).
\label{eq:Bthin-large}
\end{equation}

Now approach the threshold from below: with $\delta\equiv1-\T$ and $0<\delta\ll1$, one has $\sigma-\sigcrit=-\sigcrit\delta$, and
\eqref{eq:rhow} gives $\rho\simeq(2\delta H_tH_f)^{-1/2}$. The first term in \eqref{eq:Bthin-large} then scales as $\delta\cdot\delta^{-3/2}=\delta^{-1/2}$ with a \emph{negative} coefficient, while the second term also scales as $\delta^{-1/2}$ but with a \emph{positive} coefficient, since $L_f>L_t$. The two are of the same order: keeping only the first would give the negative
coefficient $-2\pi^2\sigcrit(2H_tH_f)^{-3/2}\delta^{-1/2}$ and hence $B_{\rm thin}\to-\infty$ at threshold -- a physically unacceptable result. The second term, of the same order, reverses the sign.

Using $L_f-L_t=(H_t-H_f)/(H_tH_f)$, the combined coefficient of $\delta^{-1/2}$ is
\begin{equation}
\begin{split}
2\pi^2(2H_tH_f)^{-3/2}\big[-2(H_t-H_f)+6(L_f-L_t)H_tH_f\big]
&=2\pi^2(2H_tH_f)^{-3/2}\cdot4(H_t-H_f)\\
&=\frac{2\sqrt2\,\pi^2(H_t-H_f)}{(H_tH_f)^{3/2}}>0,
\end{split}
\label{eq:coeff-delta}
\end{equation}
where the positivity follows from $H_t>H_f$. The constant term in \eqref{eq:Bthin-large} is $4\pi^2(L_t^2-L_f^2)$ and the remaining terms are $O(\rho^{-1})=O(\delta^{1/2})$. Hence
\begin{equation}
B_{\rm thin}=\frac{2\sqrt2\,\pi^2(H_t-H_f)}{(H_tH_f)^{3/2}}\,\delta^{-1/2}
+4\pi^2(L_t^2-L_f^2)+O(\delta^{1/2}),
\end{equation}
which is \eqref{eq:thresholdasym}: the action diverges positively as $\T\to1^-$, with the exponent $-1/2$ quoted in Section~\ref{sec:thinwall}; as noted in observation (iii) of Section~\ref{sec:bounces}, this exponent is not confirmed on exact bounce solutions here.

As a numerical check, take $H_f=1$, $H_t=1.1$ ($\sigcrit=0.2$) and $\sigma=0.199$ ($\T=0.995$, $\delta=0.005$). Direct evaluation of
\eqref{eq:Bthin} at the stationary radius gives $B_{\rm thin}=27.7534$, while the two-term asymptotic gives $2.4197\times(0.005)^{-1/2}-6.8516=27.3676$. The difference, $\approx0.39$, is the expected $O(\delta^{1/2})$ correction once the leading divergent and the constant terms have both been retained.

%=====================================================================
\section{\large{Outward-rounded interval certificate}} \label{Appendix.E}

This appendix certifies, by outward-rounded interval arithmetic, that the dissipation margin appearing in Proposition~\ref{prop:diss} is strictly positive. The constants are evaluated with $80$-digit outward-rounded interval arithmetic using \texttt{mpmath.iv}. This is a reproducible numerical certificate, not a proof-assistant-verified formal proof.

For clarity, the two quantities being compared are
\begin{equation}
D_{\min}=3H_f\,p_{\min}(0.3-\phtop),\qquad
p_{\min}=\sqrt{2\,[V(0.3)-V_f]},
\label{eq:interval-Dmin}
\end{equation}
and
\begin{equation}
D_{\max}\equiv\varepsilon=V_f-V_t,
\label{eq:interval-Dmax}
\end{equation}
the latter being the maximum available dissipation. All operations, including the square root, are performed with outward rounding.

The stationary points are isolated by interval bisection applied to $V'$. For each of the three resulting brackets, the interval evaluation of $V'$ at the two endpoints has opposite signs, while the interval evaluation of $V''$ has a strict nonzero sign throughout the bracket; each bracket therefore contains exactly one simple root of $V'$. Since $V'$ is cubic it has at most three real roots, so these three brackets exhaust them.

The factorisation \eqref{eq:factor} has a double root at $\phf$ and two simple roots $a$ and $b$. The double root is identified from the stationary-point root $\phf$ and the exact factorisation, not by a sign-change test. The two simple roots are enclosed by interval bisection, with opposite signs of the interval evaluation at the endpoints. In particular, the lower endpoint of the enclosure for $a$ is strictly greater than $0.3$, establishing $a>0.3$.

It remains to verify the potential bound used in Proposition~\ref{prop:diss}. On $[\phtop,0.3]$, $V''$ is a convex quadratic whose interval evaluations at both endpoints are strictly negative. Since the maximum of a convex function on a compact interval is attained at an endpoint,
\[
V''(\phi)<0\qquad\text{for }\phi\in[\phtop,0.3].
\]
With $V'(\phtop)=0$, it follows that $V'(\phi)<0$ for $\phtop<\phi\le0.3$, so $V$ decreases across the interval and
\begin{equation}
V(\phi)\ge V(0.3)\qquad\text{for }\phi\in[\phtop,0.3],
\end{equation}
which is the potential inequality required for the lower bound on the scalar speed.

The final interval evaluation gives
\begin{equation}
\begin{split}
D_{\min}-D_{\max}\in\bigl[\,
&0.1036223737163223013902599669084695329862,\\
&0.1036223737163223013902599669084695329863\,\bigr],
\end{split}
\label{eq:interval-gap}
\end{equation}
with endpoints computed at a working precision of $80$ digits and rounded outward to $40$ decimal places for display. The enclosure is strictly positive, in agreement with the five-decimal value in \eqref{eq:Dmargin}. The separate bounds
\begin{equation}
D_{\min}>0.1889903,\qquad D_{\max}<0.0853680
\end{equation}
also hold as interval inequalities. Thus the contradiction in Proposition~\ref{prop:diss} does not depend on rounding the displayed decimal values.

The certificate is stable under the precision used to isolate the input roots: with $18$-decimal root brackets, one obtains the wider enclosure
\begin{equation}
D_{\min}-D_{\max}\in\bigl[\,0.1036223737163222963,\;
0.1036223737163223072\,\bigr],
\end{equation}
which contains the one above and remains strictly positive. The conclusion is therefore insensitive to the root-bracket precision.

For completeness, the auxiliary inequality $\sigma_->2(H_t-H_f)$ is evaluated separately using high-precision numerical quadrature; it is not part of this interval certificate and is not required for Proposition~\ref{prop:diss}.

%=====================================================================
\section{\large{Numerical-methods details}} \label{Appendix.F}

This appendix collects the solver settings for all numerical computations reported in the main text, to facilitate reproducibility. The tolerances below refer to the numerical solvers; they should not be interpreted as rigorous bounds on the total numerical error.

\paragraph{Shooting scans (Section~\ref{sec:numerics}).} The initial-value problems were integrated with adaptive DOP853 \cite{Hairer1993}, $\mathrm{rtol}=10^{-10}$, $\mathrm{atol}=10^{-12}$, maximum step $0.05$ (and $0.02$ as a check: the counts and constraint residuals are unchanged at the quoted precision), start $\xi=10^{-3}$ from \eqref{eq:expansion}, termination at $\phi=3$. Both the endpoint and whole-trajectory constraint residuals are recorded, using the normalisation $\mathcal{C}_{\rm norm}$ of  Section~\ref{sec:numerics} (Remark~\ref{st:cnorm}).

\paragraph{Turning-point audit (Section~\ref{sec:turning}).} Sign changes of $\phi'$ with $|\phi'|>10^{-9}$, and crossings of $\phf$, monitored on all $401$ central values of the $401$-sample scan. Terminating trajectories (those triggering the stopping condition $\phi=3$) are monotonic increasing and trivially give zero counts; the non-trivial check is therefore on the reaching trajectories. All counts are zero, in agreement with Lemma~\ref{lem:mono}.

\paragraph{Collocation search (Section~\ref{sec:colloc}).} The collocation boundary-value problem was solved using \texttt{solve\_bvp} \cite{Virtanen2020}, with $4001$ initial nodes, tolerance $10^{-8}$, and $\mathrm{bc\_tol}=10^{-10}$; six guesses (homogeneous, linear, two tanh walls, near-barrier, quadratic bubble) $\times$ four cutoffs $X=6,8,10,12$; centre conditions Taylor-consistent to the order shown in \eqref{eq:expansion}. The constraint is monitored, not imposed (Remark~\ref{st:colloc}).

\paragraph{Collocation, genuine bounces (Section~\ref{sec:bounces}).} \texttt{solve\_bvp} with tolerance $10^{-7}$, $X=\xi_w+6$, TW initial guess with $\sigma=c\,\sigdeg$ (used only to set the initial wall-radius estimate, not imposed as a constraint), and mesh clustered at the wall (initial mesh density proportional to $|\phi'(\xi)|$ from the TW guess, so that the wall region is resolved). The Einstein constraint is monitored independently.

\paragraph{Trajectory identity tests (Section~\ref{sec:identities-test}).} DOP853 with $\mathrm{rtol}=10^{-13}$, $\mathrm{atol}=10^{-15}$, applied to the differential identities for $E$ and $f$, together with the corresponding integrated relations.

\paragraph{Interval audit (Appendix~\ref{Appendix.E}).} $80$-digit outward-rounded interval arithmetic with \texttt{mpmath.iv}, used to certify the dissipation margin of Proposition~\ref{prop:diss}.

\paragraph{Superpotential continuation (Section~\ref{sec:super}).} DOP853 with $\mathrm{rtol}=10^{-12}$, $\mathrm{atol}=10^{-14}$, maximum step $2\times10^{-3}$, starting at $\phi=\phf+\delta$ with $\delta=10^{-5}$ (and analogously for the other extrema), with a terminal event triggered when the radicand $(V+3W^2)/2$ falls below a small positive threshold (integration stops because the real branch ceases to exist).

\paragraph{Neighbouring families (Section~\ref{sec:audit}).} $\sigma_-$ by adaptive quadrature with relative tolerance $10^{-13}$ (Family A) and $10^{-12}$ (Family B); $a$ is the first root of $V-V_f$ beyond the barrier top on the side of the true vacuum; the false vacuum is the \emph{higher-energy} minimum, independently of its position on the field axis (Remark~\ref{st:labA}). The audited families contain $45$ and $180$ models, respectively.

\paragraph{Trial profiles (Section~\ref{sec:trial}).} Residuals evaluated on $2\times10^4$ uniformly spaced points in $[0.05,8]$ (the same interval as in Section~\ref{sec:trial}); $I_{\rm tr}$ both in closed form and by adaptive quadrature.

\section{\large{Verification summary and code availability}} \label{Appendix.G}

The supplementary scripts (Python~3 with NumPy, SciPy, mpmath and SymPy; Matplotlib is additionally required for figure generation) reproduce the numerical results and check the algebraic identities and consistency relations listed in this appendix. The scripts are supplied as separate files; they are not reproduced  here. Table~\ref{tab:verify} lists each file, the claims it regenerates and  the outcome.

\begin{table}[ht]
\centering
\caption{Verification summary and provenance.}
\label{tab:verify}
{\small
\setlength{\tabcolsep}{4pt}
\renewcommand{\arraystretch}{1.15}
\begin{tabular}{@{}>{\raggedright\arraybackslash}p{0.28\linewidth}%
                >{\raggedright\arraybackslash}p{0.42\linewidth}%
                >{\raggedright\arraybackslash}p{0.22\linewidth}@{}}
\toprule
Script & Content & Result\\
\midrule
\texttt{common.py} & shared definitions & imported\\
\texttt{verify\_core.py} & constants, factorisations, proof numbers, thin wall,
scaling, actions, symbolic identities, BF/spectrum, trial profile, $\sigdeg$ &
$197/197$ pass\\
\texttt{interval\_\allowbreak certificate.py} & $80$-digit audit of
Proposition~\ref{prop:diss} & all pass\\
\texttt{exact\_\allowbreak identities\_\allowbreak check.py} &
finite-interval identities & $6/6$ pass\\
\texttt{shooting\_scans.py} & $401$ and $562$ scans, trajectories, bisection,
residuals, turning audit & counts reproduced\\
\texttt{collocation\_\allowbreak test.py} & BVP, six guesses $\times$ four
cutoffs & homogeneous only\\
\texttt{superpotential\_\allowbreak continuation.py} & continuation,
normalisations, large-field behaviour & values reproduced\\
\texttt{parameter\_\allowbreak family\_\allowbreak audit.py} & Family A
($45$ models), energy-based labelling & $45/45$ excluded\\
\texttt{audit\_\allowbreak family\_B.py} & Family B ($180$), energy-based
labelling & $180/180$ excluded\\
\texttt{constraint\_\allowbreak trajectory\_\allowbreak max.py} &
whole-trajectory constraint maxima & reproduced\\
\texttt{bounce\_\allowbreak construction.py} & genuine bounces of $V(\phi/c)$ &
converged\\
\texttt{bounce\_\allowbreak continuation.py} & $c=0.01$--$0.05$ & bounds hold\\
\texttt{bounce\_\allowbreak lemma\_checks.py} & lemma consequences on bounces &
all hold\\
\texttt{make\_figures.py} & Figures~\ref{fig:bounce}--\ref{fig:potential} & ---\\
\bottomrule
\end{tabular}}
\end{table}

Run \texttt{run\_all.sh}. Quantities that depend on the  solver version or step size (constraint residuals) may differ in the last  digits; all qualitative statements are insensitive to this. Two conventions  must be kept distinct: the endpoint and whole-trajectory constraint residuals  (Remark~\ref{st:cnorm}), and the two superpotential normalisations (Section~\ref{sec:super}).

\subsection*{Data availability}
The scripts and their logs are supplied as supplementary files. The  finite-domain shooting data are diagnostic only and are not used to establish  the non-existence theorem. No external experimental dataset was generated or analysed.

\end{appendices}

%=====================================================================

\end{document}